\documentclass[amsmath, twocolumn]{aastex702}

\newcommand{\pdet}{P_\mathrm{det}}
\newcommand{\mpdet}{\bar{P}_\mathrm{det}}
\newcommand{\emax}{\varepsilon_{\max}}
\newcommand{\dmid}{d_\mathrm{mid}}
\newcommand{\chieff}{\chi_\mathrm{eff}}
\newcommand{\dchirp}{D_\mathrm{chirp}}
\newcommand{\Msun}{M_\odot}

\usepackage{units}
\usepackage{subfigure}
\usepackage{inconsolata}
\usepackage{listings}
\defcitealias{anapdet}{L-MD25}

\begin{document}

\title{Modelling and validating the binary merger selection function in LVK O4 data}

\author[orcid=0009-0006-0860-5700]{Ana Lorenzo-Medina}
\affiliation{Instituto Galego de F\'{i}sica de Altas Enerx\'{i}as (IGFAE), Universidade de Santiago de Compostela, 15782 Santiago de Compostela, Spain}
\email[show]{ana.lorenzo.medina@rai.usc.es}

\author[orcid=0000-0003-4580-3264]{Daniel Beltran-Martinez}
\affiliation{Centro de Investigaciones Energ{\' e}ticas, Medioambientales y Tecnol{\' o}gicas (CIEMAT), E-28040 Madrid, Spain}
\email[show]{daniel.beltran@ciemat.es} 

\author[orcid=0000-0003-4639-3017]{Thomas Dent} 
\affiliation{Instituto Galego de F\'{i}sica de Altas Enerx\'{i}as (IGFAE), Universidade de Santiago de Compostela, 15782 Santiago de Compostela, Spain}
\email{thomas.dent@usc.es}


\begin{abstract}

Observations of compact binary mergers (CBCs) via gravitational waves have become an almost daily occurrence. 
  With the growing number of events, inference on properties of the astrophysical source population provides increasingly precise constraints. However, understanding the selection effects for such systems is essential to correct for detectability bias when reconstructing their intrinsic population.
  Previously, we presented a physically-motivated approximant for the probability of detection $\pdet$ 
  describing the sensitivity of the LIGO-Virgo-KAGRA (LVK) detector network in the O3 run 
  as a function of binary masses, effective spin and distance. 
  In this work, we improve the form of the $\pdet$ model, enabling it to cover a broader range of masses, and fit it to data up to 
  the second part of the fourth observing run (O4b). We validate the model by comparison to standard importance sampling methods used for LVK results: first for sensitive volume-time estimates, and second in full Bayesian hierarchical inference on O4b data using GWTC-5.0 population models. 
  Our model enables Monte Carlo samples to be drawn from any desired distribution; when applied to population inference, we can thus effectively increase the number of usable injections by over an order of magnitude.
  The fitted model and a python API are publicly available.

\end{abstract}



\section{Introduction}

Gravitational wave (GW) astronomy has entered an era of rapid growth, with the latest fourth observing run (O4) of the LIGO-Virgo-KAGRA (LVK) collaboration providing observations \citep{firstobv, aligo, VIRGO:2014yos, KAGRA:2020tym} three to four times per week thanks to the improved sensitivity of the detectors. Ten years after the first detection, the catalog of compact binary coalescences (CBCs) consists of nearly 400 GW events \citep{gwtc5catalog}, and prospects are there will be close to 500 events by the time the data from the third part of the fourth observing run is released \citep{o4run}. The time of precision GW astronomy comes in hand with unprecedented population-level science, allowing us to measure with more accuracy the properties of the population of merging black holes (BHs) and neutron stars (NSs). Formation channels and mechanisms of these objects are still broadly discussed within the scientific community \citep{Spera:2022byb}, the main ones being isolated binaries \citep{Belczynski:2017gds,Stevenson:2017tfq} and dynamical binary evolution in globular clusters \citep{Rodriguez:2016kxx,OLeary:2016ayz} or galactic centers \citep{Mckernan:2017ssq}; each formation channel is expected to produce binaries with distinct properties in their distribution. 

In order to be able to conduct rigorous population analysis, selection effects must be correctly taken into account, since our detectors are sensitive to a limited region of the parameter space and thus to a subset of the true underlying CBC population \citep{rate_predictions}. Detectability is strongly dependent on the source's parameters such as mass, distance, spins or orientation, for instance near (low distance/redshift) systems are more favorable to be detected than far ones. To get rid of this bias in the detection and be able to reconstruct the true astrophysical population, the selection function or probability of detection $\pdet$ of these systems needs to be accurately estimated \citep{pop2,gwtc3_pop, gwtc4pop, gwtc5pop}. 

Population analysis for GW data is generally performed via hierarchical Bayesian inference. The likelihood $p(\{d\}|\Lambda)$ for a set of observations ${d}$ of $N$ events with parameters $\theta$ and a population described by a set of hyperparameters $\Lambda$ is given by
\begin{equation}
    p(\{d\}|\Lambda) = \dfrac{1}{\xi (\Lambda)^N} \prod_{i=1}^N \int p(d_i|\theta_i) \pi(\theta_i|\Lambda) \mathrm{d}\theta_i \, .
    \label{eq:pop_likelihood}
\end{equation}
The term $\xi (\Lambda)$ denotes the detection fraction of a population described by a given set of hyperparameters $\Lambda$ within  
a certain spatial volume \citep{gwtc3_pop}. 
This function, which quantifies the selection biases, is given by
\begin{equation}
    \xi (\Lambda) = \int \pdet (\theta) \pi (\theta | \Lambda) \mathrm{d}\theta \, ,
    \label{eq:detection_fraction}
\end{equation}
where $\pi (\theta | \Lambda)$ is the population model for a set of events with parameters $\theta$, and $\pdet (\theta)$ is their probability of detection. 
Since it is unfeasible to integrate the detection fraction directly over the whole parameter space $\theta$, and the form of $\pdet$ is not generally known, Equation~\eqref{eq:detection_fraction} is instead computed via Monte Carlo sampling. 
This requires a set of simulated signals, known as injections, designed to characterize the sensitivity of the searches that produced an event catalog \citep{gwtc3_pop, gwtc4pop}.
Events are considered detected if they have an estimated false alarm rate (FAR) below a certain threshold, typically FAR $\leq 1/\mathrm{yr}$ \citep{pop2,gwtc3_pop,gwtc4pop, gwtc5pop}, in any of the operating search pipelines \citep{findchirp, Usman:2015kfa, Adams:2015ulm}.  
As analyzing these injection sets is computationally costly, one fixed initial distribution of simulated signals $p_\mathrm{draw}$ is chosen and importance sampling is then applied to calculate $\xi (\Lambda)$ for any population model during the inference \citep{Tiwari:2017ndi,importance_sampling}.

However, the uncertainty, and thus the usefulness of such Monte Carlo estimates depends on how well the population model matches the injected distribution of the simulated signals: 
the statistical error is controlled by the ratio $\pi / p_\mathrm{draw}$ \citep{importance_sampling,Essick:2022ojx,Talbot:2023pex}. Thus, for general forms of population model one may have very large uncertainties 
due to small numbers of injections in some regions of parameter space.  

Recently, alternative methods for estimating $\pdet$ and thus evaluating Equation~\eqref{eq:detection_fraction} have been proposed: one such approach is semi-analytic calculations which set a detection threshold on the signal-to-noise ratio (SNR) \citep{Fishbach:2017zga,Essick:2023toz,Gerosa:2024isl}. However, this approach has important drawbacks, as it relies on idealized assumptions (Gaussian stationary noise with fixed detector PSDs, thus ignoring glitches and other non-ideal behaviour), 
as well as neglecting mass/spin dependence in the search ranking statistic \citep{gstlal,Kumar:2024bfe} which implies that SNR cannot be directly mapped to significance. Two main approaches exist to overcome these limitations; a grid-based fit of mass and aligned spin sensitive volume to injections, and machine learning techniques \citep{pdetbefore, pdetbefore_2}, but neither of these models the distance dependence of $\pdet$ (partly due to the sparsity of injections at small distances under comoving-volume sampling). Recently, a neural network emulator of the selection function for O3 sensitivity was developed in \citet{callisterpdet}, but it has not yet been updated for subsequent observing runs.  

In this work we update and improve our analytical fit of $\pdet$ from \citet{anapdet} (henceforth \citetalias{anapdet}) 
for the most recent LVK data releases, with improved forms for the correction terms dependent on binary masses and spins, driven mostly by the wider mass range of the injections in O4. This improved functional form has also been applied to O1, O2 and O3 sensitivities.

In the next section we introduce the methods and data used for fitting the selection function to O4 search sensitivity.  
In Section \ref{sec:functional_forms} we then investigate the dependencies of $\pdet$ on masses and aligned spins, then discuss the global fit and likelihood evaluation in Section~\ref{sec:global_fit}. 
We present the results of applying these fitting methods to O4b data in Section~\ref{sec:o4b_results}. 

In Section~\ref{sec:comparison} we then perform two comparisons against the standard injection importance sampling used for LVK results: sensitive volume-time estimates, and full Bayesian hierarchical inference on O4b data. We show that our $\mpdet$ fit is consistent with LVK results, and that we can improve the selection statistics of the Monte Carlo integral in population inference by
avoiding the constraints of standard injections (fixed distributions and limited number of effective samples).
Finally, we summarize in Section~\ref{sec:discussion}. 

\section{Overview of Methods}
\label{sec:methods}

In order to obtain an accurate estimate of the selection function for the LIGO-Virgo-KAGRA fourth observing run, we work within the same framework as our previous O3 sensitivity fit, described in \citetalias{anapdet}. Since O4 data releases have been split into three operation periods 
(O4a from 2023 May 24 15:00:00 to 2024 January 16 16:00:00 UTC; O4b, from 2024 April 10 15:00:00 to 2025 January 28 17:00:00 UTC; and O4c, which has not had a data release yet), and each of them may have a different sensitivity, we have fitted the probability of detection separately for each period. 


The LVK search sensitivity estimates are supplied as sets of simulated GW signals for CBC sources (injections) which are added to detector data and analyzed by search pipelines.  We fit the selection function for O4a and O4b separately, using found injections, i.e.\ those with FAR $\leq 1/\mathrm{yr}$ \citep{gwtc3_pop} in any pipeline, from the GWTC-5.0 \citep{gwtc5} data release, dividing up injections according to the observing time of each run.\footnote{The O4a injections included in GWTC-5.0 correspond to GWTC-4.1, an updated version of the O4a catalog incorporating a reanalysis with improved PyCBC and GstLAL search pipeline methods \citep{gwtc5catalog, gwtc5methods}, providing improved sensitivity compared to the original GWTC-4.0 release \citep{gwtc4}.} Unlike our previous work in \citetalias{anapdet} where we only fitted $\pdet$ to BBH signals, here we consider the search sensitivity to all types of CBC source.

The parameters we choose to describe the average detectability of a system with source component masses $m_{\{1,2\}}$ are the redshifted (``detector frame'') masses $m_{\{1,2\}z} \equiv (1+z) m_{\{1,2\}}$, the luminosity distance $d_L(z)$ and the effective spin
\begin{equation}
    \chieff = \frac{m_1 s_{1z} + m_2 s_{2z}}{m_1 + m_2}\,,
    \label{chieff}
\end{equation}
where $s_{iz}$ are the dimensionless spin projections along the orbital axis for each black hole. 
The remaining spin components in the orbital plane could also affect the probability of detection of the system, but we opt not to model them, since their influence is expected to be smaller than that of $\chieff$ \citep{chip_detectability,spin_pipeline}.  Other parameters, such as angular extrinsic parameters (e.g.\ sky location and orientation), time of arrival, and detector noise realizations also affect detectability. However, since \citep[with some exceptions, e.g.][]{Stiskalek:2020wbj} such parameters are not considered relevant to population analysis, we marginalize $\pdet$ over them rather than modelling them explicitly. Selection effects are thus described via a function $\mpdet(d_L, m_{1z}, m_{2z}, s_{1z}, s_{2z})$ giving the probability of detection for a merger occurring during an observing period 
\begin{equation}
\begin{split}
    &\mpdet (d_L, m_{12z}, s_{12z}) = \\&\iint_{t_\mathrm{start}}^{t_\mathrm{end}} \pdet(d_L, m_{12}, s_{12z}, \theta_\mathrm{ext}, t) \, p(\theta_\mathrm{ext}) \, p(t)  \, \mathrm{d} t \, \mathrm{d}\theta_\mathrm{ext}
\end{split}
\raisetag{35pt}
\end{equation}
where $\theta_\mathrm{ext}$ stands for the extrinsic angular parameters of the system with their corresponding probability density functions (pdfs) $p(\theta_\mathrm{ext})$, $p(t)=T^{-1}$ is the pdf of the merger arrival time and $T=t_\mathrm{end}-t_\mathrm{start}$ is the observing duration. 

Since $\mpdet$ is already averaged over the extrinsic angular parameters of the binaries and over time, the Monte Carlo integral required to estimate the detection fraction of a population is not required to cover these parameters, unlike other approaches in the literature \citep{callisterpdet}.  This is particularly convenient for population analyses, where extrinsic parameters are typically not of direct interest, 
since the lower dimensionality of the integral may reduce the number of samples needed to achieve a given precision on the selection function.

\section{Functional form of the selection function}\label{sec:functional_forms}

As first proposed in \citetalias{anapdet}, we model the probability of detection of a source with given (redshifted) component masses and spins as a sigmoid function over distance; the form of the sigmoid is mainly determined by the known distribution of the sky position and source orientation of the source relative to a detector network.  We use the same dependence of $\mpdet$ over distance as in our previous work, inspired by \citet{FC},
so for a CBC source with given intrinsic parameters we have
\begin{equation}
 \mpdet = \frac{\emax}
  {1 + {\hat{d}_L}^\alpha \exp \left[\gamma(\hat{d}_L - 1) + \delta(\hat{d}_L^2 - 1) \right]},
  \label{pdet}
\end{equation} 
where $\hat{d}_L \equiv d_L / \dmid$ is the luminosity distance, scaled by the ``midpoint distance'' or ``sensitive distance'' $\dmid$ at which the sigmoid falls to 50\% of its maximum value, and $\emax$ is the maximum search efficiency (i.e.\ the detection probability in the limit of zero distance). These two parameters carry the dependence on redshifted masses and aligned spin: we must thus specify functional forms for $\dmid (m_{1z}, m_{2z}, \chieff)$ and $\emax (m_{1z}, m_{2z}, \chieff)$. The remaining parameters allow us to model the effects of detector noise, including fluctuating detector sensitivity, averaged over the observing run.  However, we fix $\alpha = 2.05$ to the value obtained by fitting Eq.~\ref{pdet} to FC data for fixed masses and spins (in practice we do not obtain more accurate fits if allowing $\alpha$ to vary). 

While we take the same form for $\mpdet (d_L)$ as previously
in \citetalias{anapdet}, the dependence of $\dmid$ and $\emax$ over masses and spins of the binaries has been improved for the O4 data sets. The need to explore different functional forms comes from the significant increase in the mass range of the new dataset (2–100 $M_\odot$ in O3 BBH injections vs 1–1000 $M_\odot$ in O4, covering BNS, BBH, NSBH and IMBH sources), for which the functions used previously fail to provide an adequate fit. In order to motivate the improved functional forms used for the $\dmid$ and $\emax$ corrections, we performed mass binned fits to the found injections corresponding to the GWTC-4.0 catalog \citep{gwtc4}. 
The resulting functional forms 
also provide accurate fits for the improved sensitivity O4a and O4b injections, validating our choices.

\subsection{Mass binned fits}

We choose functions for $\dmid$ and $\emax$ based on estimating them over mass bins: in each bin we consider these quantities as scalar parameters, and fit $\mpdet (d_L)$ as a function of distance only. We numerically maximize a likelihood for the found injections in logarithmically spaced bins in $m_1$ and $m_2$, such that bins over the whole mass range contain comparable numbers of found injections. For a given mass bin $\cdot^M$ we have an inhomogeneous Poisson likelihood for the found injections: 
\begin{equation}
    \ln \mathcal{L}^M = -\mu^M + \sum_i \ln \lambda^M (d_L^i) \, ,
\label{loglikelihood_o4}
\end{equation}
where $\mu^M$ stands for the expected total number of found injections in the bin and $\lambda^M$ stands for the expected density of found injections at a given distance,
\begin{equation}
    \mu^M \equiv N_{\exp} = \int _0 ^{\infty} \lambda^M(d_L) \, \mathrm{d}d_L \, ,
\end{equation}
\begin{equation}
    \lambda^M(d_L) = \mpdet(d_L) \, p(d_L) \, N_\mathrm{tot}^{M} \, .
\label{lambda_o4}
\end{equation}
%
Here, $N_\mathrm{tot}^{M} = $ $ N_\mathrm{total}$ $\int\!^M p(m_1, m_2) \, \mathrm{d}m_1 \mathrm{d}m_2$ is the expected total number of injections within the bin, and the distributions $p(\theta)$ are the pdfs for $\vec{\theta}=\{d_L, m_1, m_2\}$ \citep[for a detailed description see][]{distributions_o4}; lastly, $N_\mathrm{total}$ is the total number of originally generated injections. 

We follow the same fitting procedure as \citetalias{anapdet}, where we optimize the likelihood of found injections in two alternating steps. First we maximize the total log likelihood $\sum_M \ln \mathcal{L}^M$ over $\delta$ and $\gamma$, using the same parameter values for all mass bins; then these two parameters are instead fixed and the likelihood is maximized over $\dmid$ and $\emax$ in each mass bin. These two steps are repeated, using 
the Nelder-Mead algorithm \citep{neldermead} for each optimization, until the total log likelihood converges 
 \citep[a process known as `alternating optimization', e.g.][]{10.1007/3-540-45631-7_39}.

\subsection{Functional forms for the mass and spin dependence}

\begin{figure*}[tbp]
	\centering
    {\includegraphics[width=0.51\linewidth]{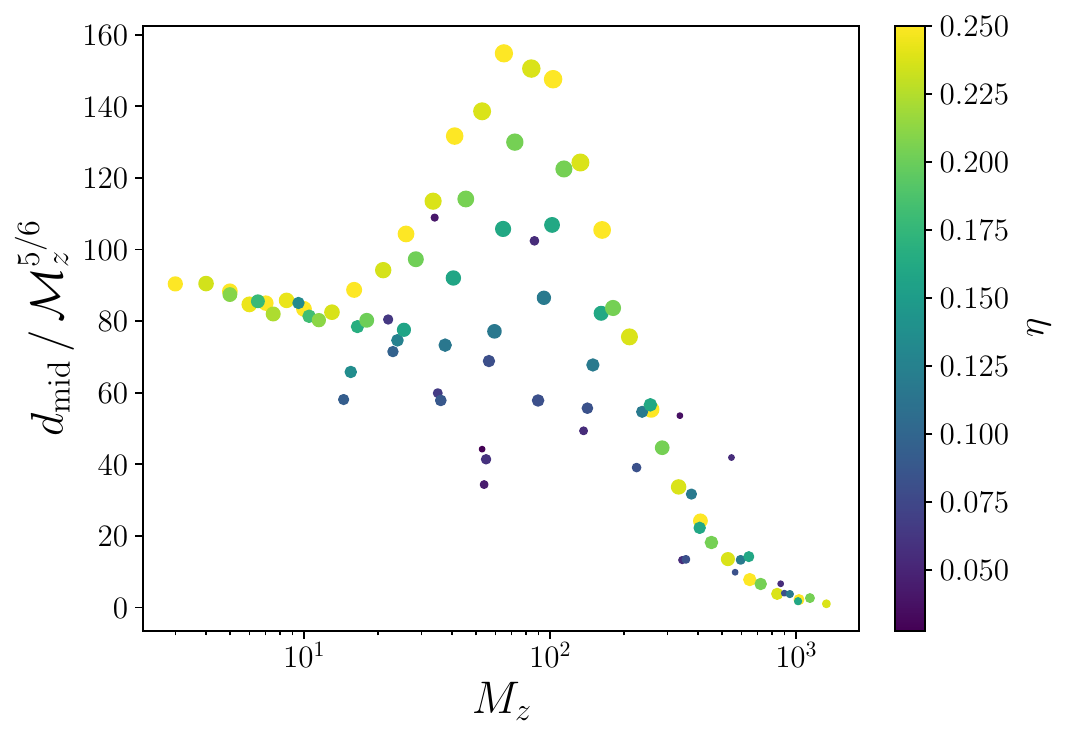}}
    {\includegraphics[width=0.47\linewidth]{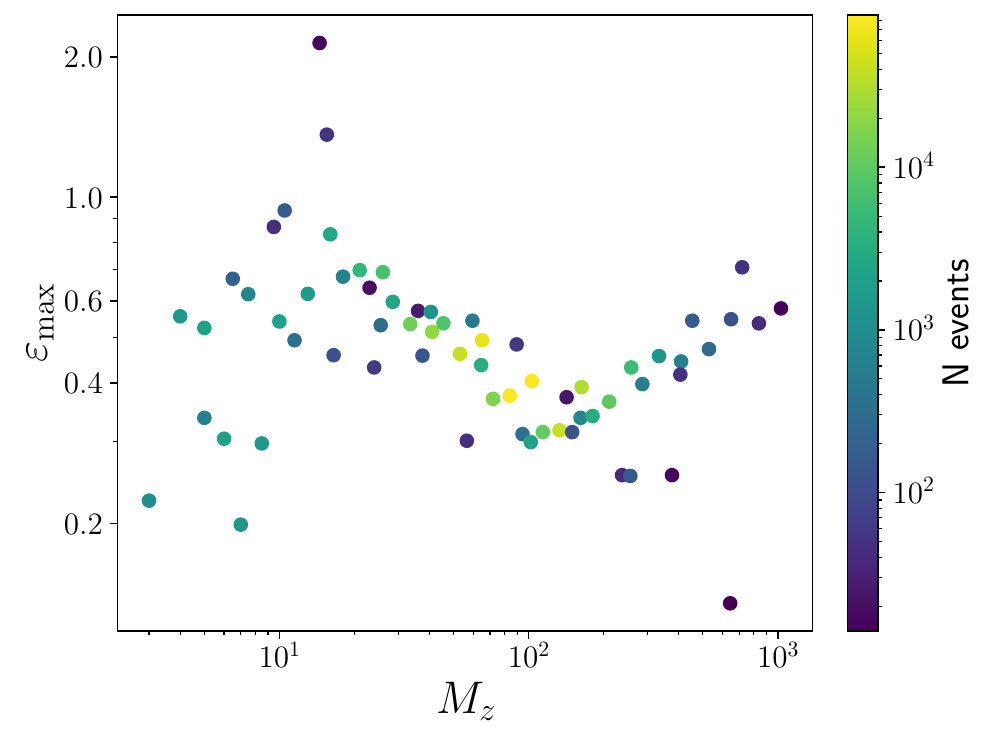}}
	\caption{Optimized values of sensitive distance (left) and maximum search efficiency (right) from mass binned fits for O4a injections, as a function of redshifted total mass.  Left: The size of the points indicates the relative number of found injections in each bin and the color scale gives the symmetric mass ratio.  Right: the color scale indicates the number of found injections per bin.}
	\label{fig:bins}
\end{figure*}

We now describe the strategy used to design functions that can accommodate the dependencies apparent in the mass binned fits. 
We keep the dependence of $\dmid$ on redshifted chirp mass $\mathcal{M}_z = (m_{1z} m_{2z})^{3/5} / (m_{1z} + m_{2z})^{1/5}$ based on the scaling of the sensitive distance in the low mass limit for the simplest inspiral model; the global constant $D_0$ then corresponds to an average detector sensitivity over the whole run, in this limit. Then we add corrections to this lowest order 
behavior in order to describe properly the remaining dependence on masses and aligned spin using a combination of additional factors, 
reaching the following expression for the sensitive distance:
\begin{equation} \label{eq:dmid_o4}
 \dmid(m_{1z}, m_{2z}, \chieff) = \mathcal{M}_z^{5/6} \, D_0 ( f_\mathrm{exp} + C f_\mathrm{gauss} ) \, e^{f_{\eta}} \, e^{f_\mathrm{AS}} \, .
\end{equation}
This functional form is motivated by inspecting the optimized sensitive distance values in the left panel of Figure~\ref{fig:bins}: 
after factoring out the theoretical $\mathcal{M}_z^{5/6}$ power law, $\dmid$ follows an exponential decay over redshifted total mass $M_z = m_{1z} + m_{2z}$, with an additional peak around $ M_z \sim \unit[90]{M_\odot}$.
We therefore model the $M_z$ dependence using an exponential and a log-normal function:
\begin{equation} \label{eq:fexp_o4}
  f_\mathrm{exp} = \exp \left[ -B M_z - L \ln (M_z) \right] \, ,
\end{equation} 
\begin{equation} \label{eq:fgauss_o4}
f_\mathrm{gauss} = \exp \left[ - \frac{\displaystyle (\ln(M_z) - \ln(\mu))^2}{\displaystyle 2 \sigma^2} \right] \, .
\end{equation} 

The influence of symmetric mass ratio $\eta = m_1 m_2/M^2$ on detectability is modelled via a correction term in $(1 - 4\eta)$ which isolates how the sensitivity varies away from the equal mass limit (i.e.\ for $\eta < 1/4$), as previously for O3 data.  We keep the same general form of aligned spin as in O3, but add an extra term in $\log (M_z)$ to be able to model the behavior across a broader mass range. These two corrections are given by
\begin{equation} \label{eq:feta_o4}
f_\eta = ( a_{01} + a_{11}M_z + a_{21}M_z^2) (1 - 4\eta) \, ,
\end{equation} 
\begin{equation} \label{eq:fAS_o4}
f_\mathrm{AS} =  \chi_\mathrm{eff} \left( c_{01} + c_{11} M_z + d_{11} \ln (M_z)\right) \, .
\end{equation}
The expression for $\dmid$ is thus always positive over the physical parameter space. 

Considering the maximum search efficiency $\emax$, this is expected to be less than 1 because the detector network does not operate over the entire time interval covered by the injections. It may also have a mass dependence due to the effects of precession, higher modes, etc. \citep{juan1, juan2, PhysRevD.97.024016, PhysRevD.106.123003}, which may cause the signal to be significantly different from the templates used by search pipelines  \citep{spin_pipeline,Harry:2016ijz,Capano:2013raa}; such differences increase the likelihood that a loud signal could be classified as a glitch or recovered with low significance. 
As in our previous investigations, the dependence of $\emax$ is mostly on redshifted total mass, shown in the right panel of Figure~\ref{fig:bins}. In contrast with the values from O3, the highest fitted values are not close to 1 but rather $\sim\!0.8$, once we restrict to bins with sufficient found injection statistics. This is consistent with the detectors operating for around 80\% of the observing run duration: specifically, there was at least one facility observing for 83.1\% of the O4a period \citep{o4allsky} and 88.7\% of the O4b period \citep{o4bopendata}.
Beyond this, we see an apparent local minimum at values just above $100\,\Msun$. The lowest mass bins also show lower $\emax$ values, but this behavior may be due to a lack of injections leaving the fit unconstrained at very low distances (where we would expect the efficiency to approach its maximum value).  
We model $\emax$ with a gaussian in $\log M_z$, such that 
\begin{equation}
    \varepsilon_{\max} (m_{1z}, m_{2z})= (1 - b_0) \, (1 - b_1 f_{\varepsilon}) \, ,
    \label{eq:emax_o4}
\end{equation}
\begin{equation}
    f_\varepsilon = \exp \left[ - \frac{\displaystyle (\ln(M_z) - \ln(\mu_\varepsilon))^2}{\displaystyle 2 \sigma^2_\varepsilon} \right] \, ,
    \label{eq:femax_o4}
\end{equation}
where we fix $b_0$ so that the highest value that $\emax$ can take corresponds to the fraction of observing time with at least one detector in each period (0.831 for O4a and 0.887 for O4b). 

\section{Global fitting method}\label{sec:global_fit}

\subsection{Likelihood evaluation}

As in our previous work, we now perform a global fit for the distance, mass and spin dependence, over all the injections. The likelihood for this fit is 
\begin{equation}
    \ln \mathcal{L} = -\mu + \sum_i \ln \lambda (d_L^i, m_1^i , m_2^i, s_{1z}^i, s_{2z}^i) \, ,
    \label{eq:global_likelihood_o4}
\end{equation}
where
\begin{equation}
\begin{split}
&\quad \lambda(d_L,m_{12z}, s_{12z},) = \\ & \mpdet(d_L, m_{12z}, s_{12z}) \, p(d_L) \, p(m_1, m_2) \, p(s_{1z}, s_{2z}) N_{\mathrm{tot}} \, ,
    \label{eq:smalllambda_o4}
\end{split}
\raisetag{30pt}
\end{equation}
\begin{equation}
    \mu = \int\! 
    \lambda(d_L, m_{12z}, s_{12z})\, \mathrm{d}m_1\, \mathrm{d}m_2\, \mathrm{d} s_{1z}\, \mathrm{d} s_{2z}\, \mathrm{d}d_L \, .
    \label{eq:nexp_o4}
\end{equation}
The expected total number of found injections $\mu \equiv N_\mathrm{exp}$ could in principle be computed with a multi-dimensional integral, but that would be computationally impractical. Instead, we use a Monte Carlo estimation based on a set of samples distributed according to the injection population:  
$N_\mathrm{exp} \simeq \sum_i \mpdet(d_{L}^i, m_{1}^i, m_{2}^i, s_{1z}^i, s_{2z}^i).$ 
However, here we need to carefully account for the process by which such samples are obtained. 
As mentioned previously, we are modelling the probability of detection of a binary with a given set of intrinsic parameters $\theta_1=\{d_L, m_1, m_2, s_{1z}, s_{2z}\}$, 
marginalized over the remaining parameters (coalescence time, sky location, inclination, polarization, coalescence phase, etc.). The data releases published by the LVK contain only injections that pass a certain cut in SNR (the so-called ``hopeless SNR cut'') because of computational cost. Any injection that has a $\mathrm{SNR}
< 5$ is discarded and not analyzed by the search pipelines, since running the full search on them would be a waste of computing time as they are essentially guaranteed to be missed.

\begin{figure}[tbp]
	\centering 
	\includegraphics[width=0.95\linewidth]{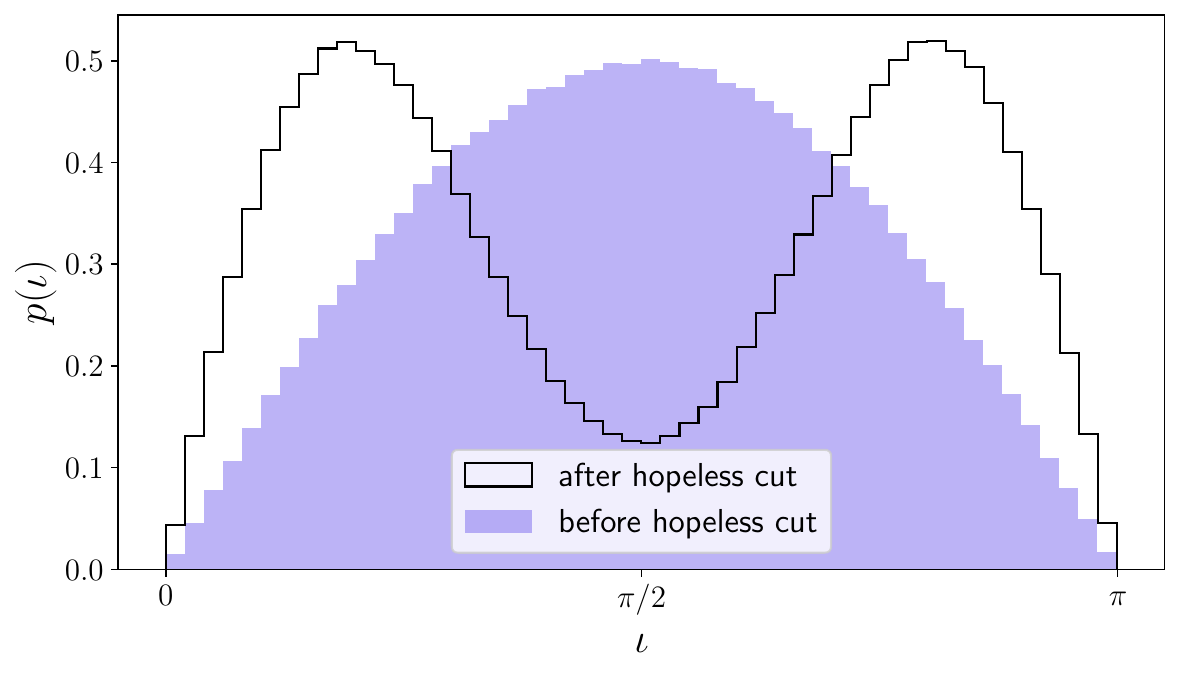}
	\caption{Distributions of the binary inclination angle $\iota$ for O4 injections, before and after the hopeless SNR cut. 
    }
	\label{fig:inclination}
\end{figure}

This cut is not independent of the extrinsic parameters; whether a given injection is ``hopeless'' also depends on its sky location and orientation relative to the detector network, since these determine the expected SNR at fixed intrinsic parameters and distance \citep{FC, findchirp}. As a result, the injections that survive the hopeless cut have a different distribution of angular parameters for a fixed $\theta_1$; as shown in Figure~\ref{fig:inclination}, they are preferentially drawn from orientations/sky positions favorable to detection.

Since our model of $\mpdet$ is designed to give the detection probability marginalized over the angular parameters given the original (astrophysically correct) distribution, an injection with SNR below threshold may not necessarily have very low $\mpdet$. This means that 
when using an injection set that has been reduced by the hopeless cut, unfavorable angular configurations are systematically under-represented; the set thus omits some points where $\mpdet$ would make a nonzero contribution to the $N_{\exp}$ estimate. In order to avoid this bias in the calculation, we need to evaluate Eq.~\eqref{eq:nexp_o4} using a set of ``pre-hopeless'' injections which retain the original distribution over angular parameters before applying any cut. 

The dataset of original pre-hopeless SNR cut samples is not available. 
We therefore re-generated an equivalent set of samples from the same distributions originally used for the search sensitivity estimates (see \citet{gwtc3, gwtc4, gwtc5}), both for O3 and O4 catalogs. The distributions for GWTC-3 are described in Appendix A of \citetalias{anapdet} and the ones for GWTC-5.0 can be found in \citet{distributions_o4}.

In our previous work fitting the selection function for O3 sensitivity, we didn't account for the need to evaluate $N_\mathrm{exp}$ using pre-hopeless injections, using instead only the samples available in the data release (which, as noted, have a SNR cut applied). 
Having identified that this was an error, we have redone the whole fit with an appropriate injection set, with no SNR cut: corrected code and results are publicly available at \url{https://github.com/AnaLorenzoMedina/cbc_pdet}. The main difference in the resulting fitted parameters is a decrease in the sensitive distance by a factor of $\sim\! 0.8$ for a typical stellar-mass BBH merger. 

\subsection{Chirp distance cut}

In estimating $N_\mathrm{exp}$ via Monte Carlo using ``pre-hopeless'' injections (i.e.\ without applying a SNR cut), we still face computational cost limitations.  A complete set of injections corresponding to O4b contains $\sim\,$437 million samples: optimizing the likelihood using all of these is neither efficient nor feasible. Instead we first apply a cut in detector frame \textit{chirp distance} $\dchirp$. 
The motivation is similar to the hopeless SNR cut, but we base the cut only on quantities used for evaluating $\mpdet$ in order not to bias the likelihood calculation. To implement the cut, we discard samples (effectively setting $\mpdet$ to zero)  for which
\begin{equation}
    \dchirp \equiv \left ( \dfrac{\mathcal{M}_\mathrm{BNS}}{\mathcal{M}_z} \right )^{5/6} d_L \, \geq \unit[1000]{Mpc}\, ,
    \label{eq:dchirp}
\end{equation}
where $\mathcal{M}_\mathrm{BNS}$ is the chirp mass of a binary with $m_1=m_2=\unit[1.4]{M_\odot}$ \citep{findchirp}\footnote{Note that \citet{findchirp} contains an error in the expression for $\dchirp$; we use the corrected form.}. 
\begin{figure*}[tbp]
	\centering 
	\includegraphics[width=\linewidth]{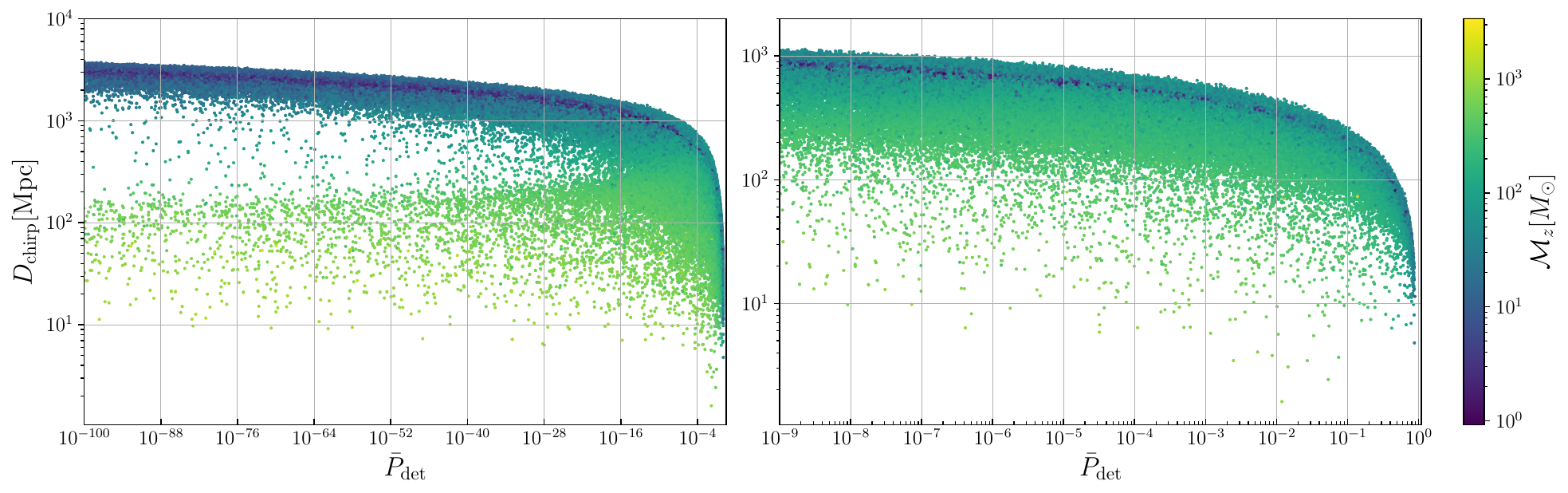}
	\caption{Scatter plot of the redshifted chirp distance $D_\mathrm{chirp}$ versus the probability of detection for O4b pre-hopeless injections, colored by redshifted chirp mass.  The left panel shows a complete range of values, whereas the right panel highlights a restricted region with non-negligible $\mpdet$. Here, $\mpdet$ was computed from fitting O4b injections without a cut in $\dchirp$, using 2\% of the pre-hopeless injection set for the likelihood evaluation. Samples with $D_\mathrm{chirp} \gtrsim \unit[10^3]{Mpc}$ have a near-zero probability of detection. 
    }
	\label{fig:dchirp}
\end{figure*}
The maximum $\dchirp$ 
was determined 
by examining a preliminary fit for $\mpdet$ 
(Figure \ref{fig:dchirp}); we find that $\mpdet$ falls bellow $10^{-7}$ beyond $\dchirp \sim \unit[1000]{Mpc}$. Injections beyond this threshold are effectively undetectable and contribute a negligible amount to the cumulative $\mpdet$ summed over the population.

We again perform the maximization of the likelihood~\eqref{eq:global_likelihood_o4} by alternating two steps, first optimizing the sensitive distance $\dmid$ parameters, and then optimizing the parameters controlling the shape of the sigmoid ($\gamma$, $\delta$ and $\emax$), until the difference in the log likelihood is less than 0.1. 

\section{O4b optimized fit}\label{sec:o4b_results}

In this section we present the optimized $\mpdet$ model for the O4b run following the methods presented above; the fitted model for O4a is qualitatively similar (see Appendix~\ref{appendix:o4a} for details). 
\begin{figure}[tbp]
	\centering 
	\vspace*{0.5cm}
    \includegraphics[width=\linewidth]{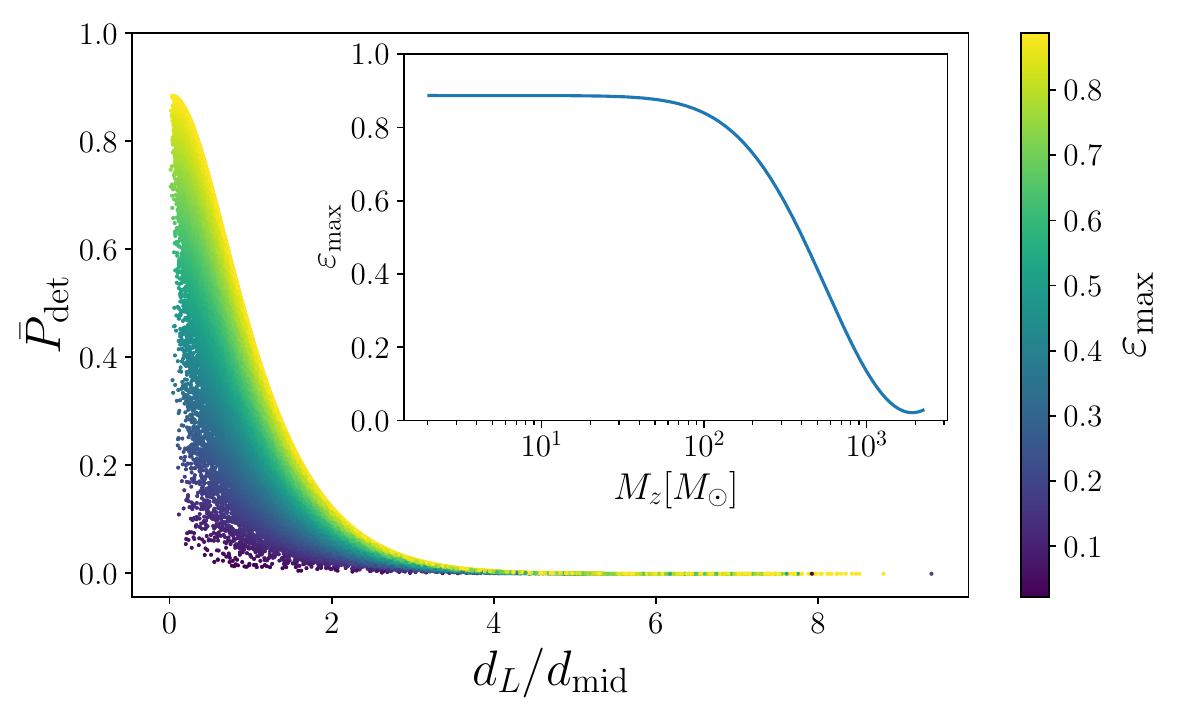}
    \includegraphics[width=\linewidth]{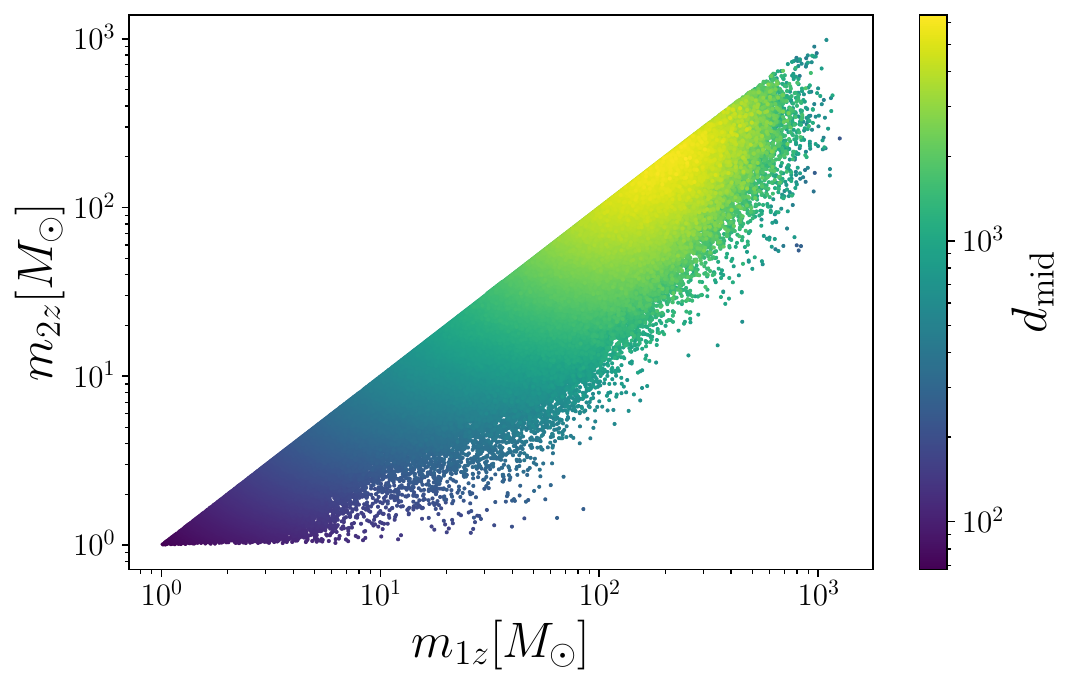} 
	\caption{Mass and distance dependence of the selection function fitted to GWTC-5.0 data. The top panel shows the probability of detection over distance rescaled to $\dmid$, for O4b injections; points are  colored by the maximum search efficiency $\emax$.  Inset: Dependence of $\emax$ on the redshifted total mass, causing the spread in $\mpdet$ at a given scaled distance. The bottom panel shows the variation of sensitive distance $\dmid$ values 
    with redshifted masses.
    }
	\label{fig:pdet_o4b}
\end{figure}
Values of $\mpdet$ for injections from the GWTC-5.0 public release 
are shown in Figure \ref{fig:pdet_o4b} (top) over distance rescaled by $\dmid$, with the maximum search efficiency $\emax$ as a function of $M_z$. 
The maximum efficiency $\emax$ remains constant at its maximum value, which is mainly determined by the detector duty cycle, over the range of masses covering most BBH detections \citep{gwtc4pop, gwtc5pop}.  Above $M_z \sim \unit[100]{M_\odot}$ it declines steadily, dropping towards zero by $M_z \sim \unit[1500 -2000]{M_\odot}$. Such behavior reflects the fact that very high-mass systems are intrinsically harder to detect, due to various features of their strain signals: few cycles in band, higher influence of precession and/or non-dominant modes, etc.. 
For current population studies, the most massive BBH 
detected is GW231123 with a total mass of $\sim\! \unit[240]{M_\odot}$ \citep{GW231123}; any effect in this mass range is relatively mild. 

Next we consider the dependence of the sensitive distance on masses and aligned spins. The bottom panel of Figure~\ref{fig:pdet_o4b} shows the values of $\dmid$ over detector frame masses for GWTC-5.0 injections. We find behavior similar to our fit for O3 sensitivity, with a factor $\sim\! 1.3$ increase in sensitive distance (comparing against corrected results from the fit using pre-hopeless injections). The $\dmid$ global maximum also shifted from $M_z \sim \unit[150]{M_\odot}$ to $M_z \sim \unit[200]{M_\odot}$. The dependence of $\dmid$ on $m_{1,2z}$ reflects the fact that heavier binaries produce stronger signals (easier to detect and thus larger horizon distance), up to the point where the merger leaves the detector's frequency band and the sensitivity drops. 

\begin{figure}[tbp]
	\centering
    \includegraphics[width=\linewidth]{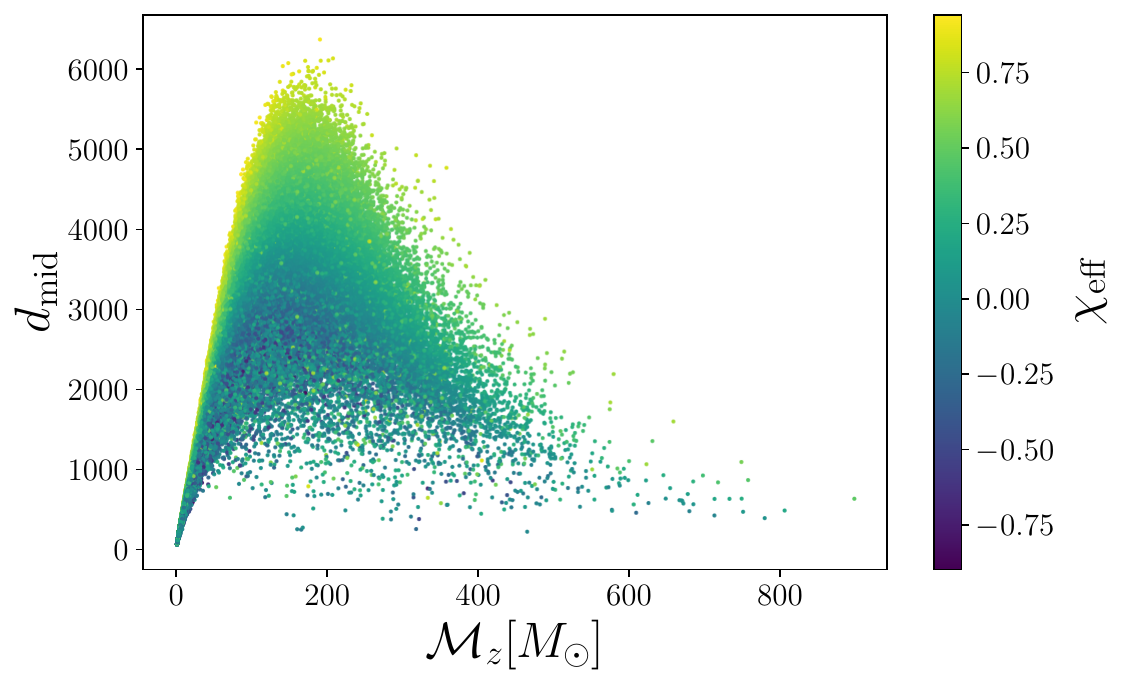}
    \includegraphics[width=\linewidth]{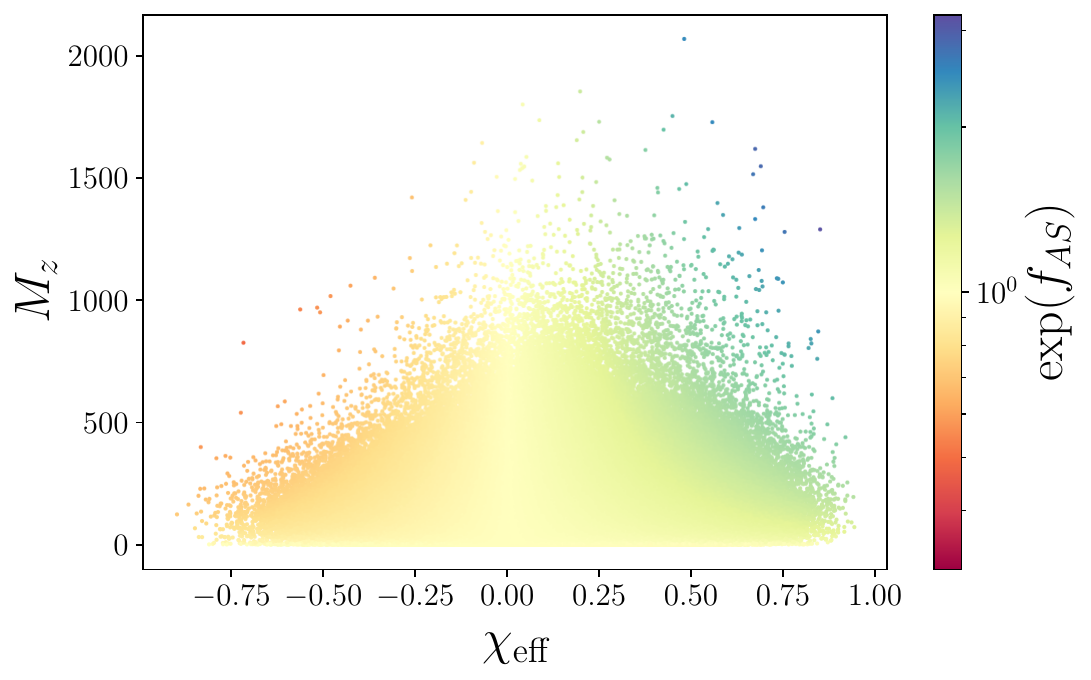}
	\caption{Mass and aligned spin dependence of the sensitive distance for O4b injections, in terms of 
    redshifted chirp mass $\mathcal{M}_z$ and effective spin $\chieff$ (top), along with the explicit $\chieff$ correction to $\dmid$ (bottom).}
	\label{fig:dmid_o4b}
\end{figure}

The effect of aligned spins in $\dmid$ is shown in Figure~\ref{fig:dmid_o4b}; for fixed redshifted chirp mass, systems with higher $\chieff$ have larger sensitive distance. That is consistent with the fact that aligned spin binaries present more cycles during the inspiral part of the signal, making them easier to detect \citep{chieff,chieff_effects,Hoy:2021rfv}.  The impact of the correction due to $\chieff$ in $\dmid$ is displayed in the bottom panel, with increasingly strong $\chieff$ dependence as $M_z$ grows. 

\subsection{Consistency checks and fit uncertainties}

Following the methodology of \citetalias{anapdet}, we compare the cumulative distributions (CDFs) of detected injections, as predicted by our $\mpdet$ model, over several parameters with the actual cumulative counts of found injections from the GWTC-5.0 release. As shown in Figure~\ref{fig:cdfs_o4b} in Appendix~\ref{appendix:cdfs}, our fit accurately predicts the number and distribution of found injections over distance, masses and aligned spins.
We quantify the agreement using the Kolmogorov-Smirnov (KS) statistic, which measures the maximum deviation between two CDFs, finding deviations of $\leq 8 \times 10^{-3}$ across all the parameters used for fitting.
We also evaluate cumulative distributions over the precessing spin parameter $\chi_\mathrm{p}$, which parametrizes the rate of relativistic precession of the orbital plane \citep{Hannam:2013oca}. The agreement between our $\mpdet$ fit and the actual found injections implies that, at least for the injected distribution, $\chi_\mathrm{p}$ has a negligible overall effect on detectability, supporting our choice of not modeling it explicitly.

In order to assess the statistical uncertainty of the estimation of the selection function, we performed a bootstrap resampling of both injection sets. 
The resulting uncertainty bands in the fitted parameters, shown in Figure~\ref{fig:dmid_emax_boots} in Appendix~\ref{appendix:bootstraps}, are narrow across all parameter space, indicating that the functional form of $\mpdet$ is well constrained by the injections, thus fit parameter uncertainty has a 
quite small effect on our estimated selection function. 
Compared to our previous 
work for GWTC-3 BBHs \citepalias{anapdet}, the statistical uncertainty is now considerably smaller (particularly in $\emax$) as a result of the larger number and parameter range of injections available, and possibly also due to the more robust functional forms adopted here.

\section{Validation against direct importance sampling}\label{sec:comparison}

In order to validate our $\mpdet$ approximant, we compare its performance against standard injection reweighting methods, which estimate the sensitivity of the search via the detection fraction or detection efficiency $\xi$ given by Equation~\eqref{eq:detection_fraction}. We perform two tests: an initial comparison of sensitive hypervolume estimates (Section~\ref{sec:vt}), and a full hierarchical inference on O4b observations (Section~\ref{sec:hierarchical_inference}). Both analyses make use of the detection fraction, defined in Eq.~\eqref{eq:detection_fraction}. 
Recall that the selection function depends on more parameters than the ones needed to describe the population; apart from the source intrinsic parameters and the distance or redshift, the detectability of a signal is also affected by its extrinsic angular parameters $\theta_\mathrm{ext}$ and time of arrival (and the detector noise realization). The population model does not explicitly specify these, instead assuming isotropic/uniform priors; thus we can write
\begin{equation}
    \xi(\Lambda) = \int \pdet(\theta_1, \theta_\mathrm{ext}, t) \,  \pi( \theta_1| \Lambda) \, p(\theta_\mathrm{ext}) \, p(t) \, \mathrm{d} \theta_\mathrm{ext} \, \mathrm{d} t \, \mathrm{d} \theta_1 \, ,
    \label{eq:pdet_full_definition}
\end{equation}
where $\pi( \theta_1| \Lambda)$ is the population model (described by hyperparameters $\Lambda$) over event parameters $\{\theta_1\} = (m_1, m_2, \vec{s}_1, \vec{s}_2, z )$, 
$p(\theta_\mathrm{ext})$ is the extrinsic parameter distribution, and $p(t)$ is the distribution of arrival time over the observing period. Integrating over $\theta_\mathrm{ext}$ and $t$ gives the marginalized detection probability $\mpdet$ and the detection fraction then reduces to
\begin{equation}
    \xi(\Lambda) = \int \mpdet(\theta_1) \, \pi (\theta_1 |\Lambda) \, \mathrm{d} \theta_1 \, .
    \label{eq:det_frac_marginalized}
\end{equation}

Standard importance sampling methods estimate $\xi (\Lambda)$ for the population of interest by reweighting injections.  The Monte Carlo estimator 
of the detection fraction integral for a population evaluated using the results of an injection campaign is \citep{Essick:2025zed}:
\begin{equation}
    \hat{\xi}(\Lambda) = \frac{1}{N_{\rm total}} \sum_{i}^{N_\mathrm{found}} \frac{\pi(\theta_i | \Lambda)}{p_{\rm draw}(\theta_i)} \, ,
    \label{eq:det_frac_gwpop}
\end{equation}
where $N_\mathrm{total}$ is the total number of generated injections, 
$N_\mathrm{found}$ is the number of injections which surpass a significance threshold in the search pipelines, for example $\mathrm{FAR}<1\ \mathrm{yr}^{-1}$ \citep{gwtc5catalog}, 
and $p_{\rm draw}$ is the draw probability of the samples injected.
This estimator relies on deterministic estimation of the $\pdet$ term, taking the value $0$ if the injection was missed (\textit{i.e.}\ not recovered by the search pipelines) or $1$ if it was found. 

An alternative strategy uses a continuous function over event parameters that approximates $\pdet$ or $\mpdet$, such as the fits presented in \citetalias{anapdet} and this work, or the grid-based and neural network approaches of \citet{pdetbefore, pdetbefore_2,callisterpdet}. 
Such a function allows the detection fraction to be evaluated via importance sampling for a set of mock samples that may be generated from an arbitrary distribution, without the restrictions of the original injection set concerning size and coverage of the parameter space. This approach can be beneficial to estimate the sensitivity to population models which are poorly constrained by injection campaigns. 
With the fitted $\mpdet(\theta_1)$ we may then take 
\begin{equation}
    \hat{\xi}_{\rm Pdet} (\Lambda) = \frac{1}{N_{\rm mock}} \sum_{i}^{N_{\rm mock}} \mpdet (\theta_{1,i}) \cdot \frac{\pi(\theta_{1,i} | \Lambda)}{\tilde{p}_{\rm draw}(\theta_{1,i})} \, , 
    \label{eq:det_frac_pdet}
\end{equation}
where for each sample we only consider the dependence on intrinsic parameters and redshift; $N_{\rm mock}$ is the number of samples generated and $\tilde{p}_{\rm draw}$ is the probability distribution from which they are drawn.
The uncertainty in detection fraction is given by the Monte Carlo sum variance, following Equation (A5) from \citet{gwtc4pop}:
\begin{equation}
\begin{split}
    \sigma^2_{\hat{\xi}_{\rm Pdet}} (\Lambda) = \frac{1}{N} \left [ \frac{1}{N - 1}\right. \sum_i^{N} &\left ( \mpdet(\theta_{1,i} ) \frac{\pi(\theta_{1,i}  | \Lambda)}{p_{\rm draw}(\theta_{1,i} )} \right )^2 \\ & \left. - \, \hat{\xi}_{\rm Pdet}(\Lambda)^2 \right ] \, .
\end{split}
\raisetag{15pt}
\end{equation}

\subsection{Sensitive volume-time estimates}\label{sec:vt}

Our first check of the $\mpdet$ fit approach uses a standard measure of search analysis sensitivity over a given observing period,
the time-volume product $\langle VT \rangle$ known as hypervolume \citep{gwtc4intro, Tiwari:2017ndi}.  This estimates the sensitivity of the search to a population of sources $\Lambda^*$ with certain intrinsic parameters $\theta_\mathrm{int}^*$, assumed to be uniformly distributed in comoving volume and source-frame time \citep[see e.g.][]{KAGRA:2021vkt}; it may be defined as
\begin{equation}
\begin{split}
 &\langle VT \rangle (\theta_\mathrm{int}^*)= \\ &\iint_0^T \int_0^\infty \pdet(\theta_\mathrm{int}^*, \theta_\mathrm{ext}, t, z) \, p(\theta_\mathrm{ext}) \, \dfrac{\mathrm{d} V_c}{\mathrm{d} z} \dfrac{\mathrm{d}z }{1+z}\, \mathrm{d}t \, \mathrm{d}\theta_\mathrm{ext} \, , 
 \label{eq:VT_int}
\end{split}
\end{equation}
where $\mathrm{d} V_c / \mathrm{d} z$ gives the differential co-moving volume and $\pdet$ is the detection probability of a signal with parameters $\theta$ at distance $z$ and a time $t$; the $(1+z)^{-1}$ factor accounts for the time dilation in the signal rate due to the expansion of the universe \citep{timedilation}. Taking an uniform distribution for the time of arrival over the observing period, $p(t)=T^{-1}$, and considering the contribution of the integral beyond a maximum redshift $z_\mathrm{max}$ to be negligible, the above equation becomes
\begin{equation}
\begin{split}
  \langle VT \rangle (\theta_\mathrm{int}^*) = T & \iint_0^T \int_0^{z_\mathrm{max}} \pdet(\theta_\mathrm{int}^*, \theta_\mathrm{ext}, t, z) \times \\ & \times p(\theta_\mathrm{ext}) \, p(t) \, \dfrac{\mathrm{d} V_c}{\mathrm{d} z} \dfrac{\mathrm{d}z}{1+z} \, \mathrm{d}t \,\mathrm{d}\theta_\mathrm{ext} \, . 
\label{eq:VT_T}
\end{split}
\end{equation}

The hypervolume is closely related to the detection fraction $\xi(\Lambda)$ of a population. 
If considering just a single value of intrinsic source parameters (mass and spin),
the population model in Equation~\eqref{eq:det_frac_marginalized} is a delta function in $\theta_\mathrm{int}$ times a redshift distribution, $\pi(\theta_1 | \Lambda^*) = \delta(\theta_\mathrm{int} - \theta_\mathrm{int}^*) \, p(z)$. Typically, $p(z)$ is taken as a power law in $(1+z)$ times the differential comoving volume \citep{KAGRA:2021vkt},
\begin{align}
    p(z) = V_\mathrm{tot}^{-1}  \,\dfrac{\mathrm{d}V_c}{\mathrm{d}z} (1+z)^{\kappa-1} \, , \notag \\
    V_\mathrm{tot} = \int_0^{z_\mathrm{max}} \dfrac{\mathrm{d}V_c}{\mathrm{d}z} (1+z)^{\kappa-1} \, \mathrm{d}z \, ,
    \label{eq:Vtot}
\end{align}
where $V_\mathrm{tot}$ is a normalization constant 
and $\kappa$ parameterizes possible evolution of the merger rate over redshift. 
For a non-evolving population (i.e.\ uniform rate in comoving units) $\kappa = 0$, as in the definition of $\langle VT \rangle$.  
Combining Equation~\eqref{eq:VT_T} and~\eqref{eq:Vtot}, we can write
\begin{equation}
\begin{split}
    \langle VT \rangle (\theta_\mathrm{int}^*) = & V_\mathrm{tot} \cdot T \iint_0^T \int_0^{z_\mathrm{max}}  \pdet(\theta_\mathrm{int}^*, \theta_\mathrm{ext}, z, t) \times \\ & \times p(\theta_\mathrm{ext}) \, p(t) \, p(z) \, \mathrm{d}z \, \mathrm{d}t \,\mathrm{d}\theta_\mathrm{ext} \, . 
\label{eq:VT_integrated}
\end{split}
\raisetag{15pt}
\end{equation}
\setlength{\subfigcapmargin}{12pt}
\begin{figure*}[tbp]
	\centering
    \subfigure[Sensitive hypervolume $\langle VT \rangle$ obtained from our
    $\mpdet$ model at each central mass point, setting $\chieff=0$.]{\includegraphics[width=0.55\textwidth]{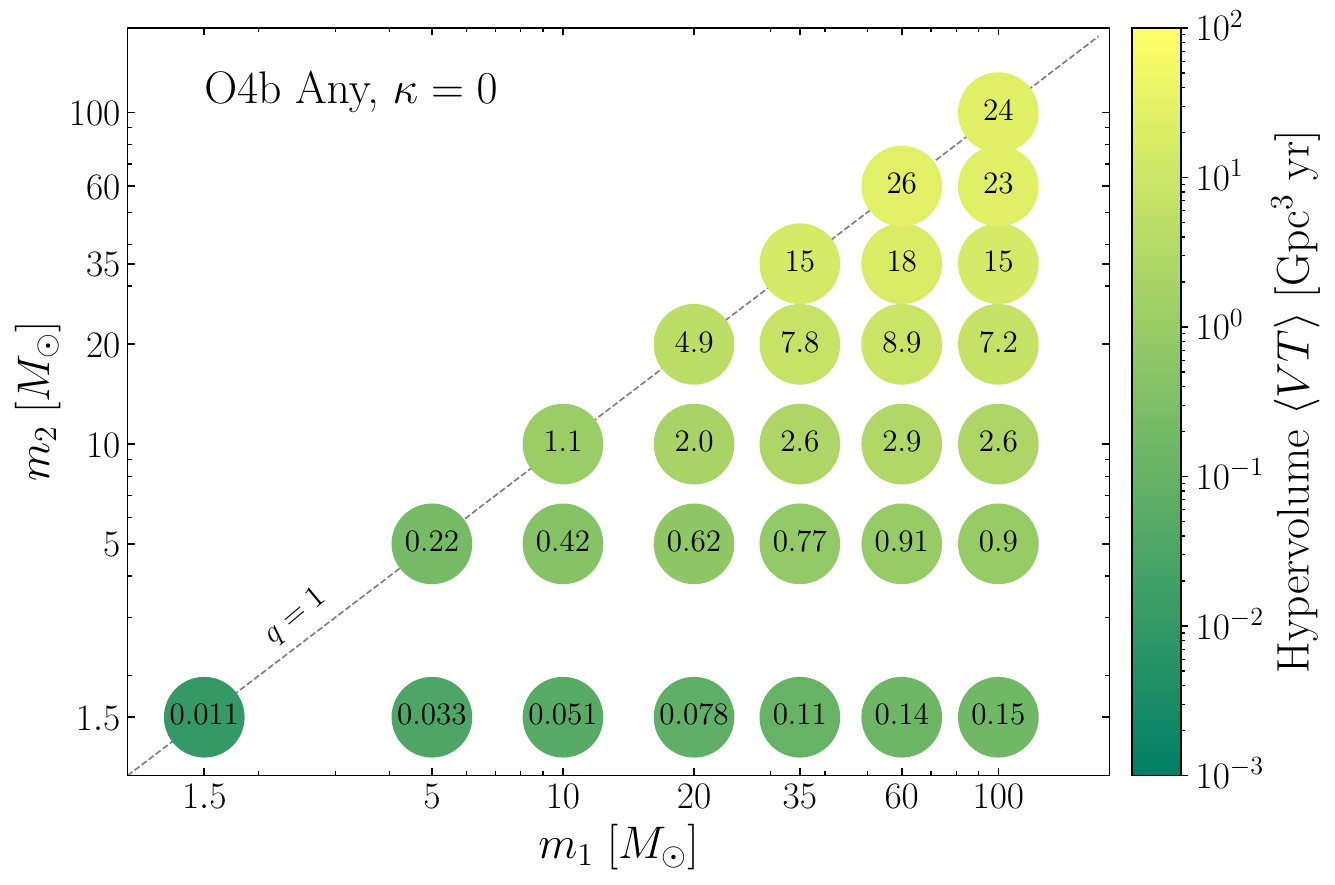}}
    \subfigure[Sensitive hypervolume $\langle VT \rangle$ obtained by standard injection reweighting.  
    Figure reproduced from \citep{gwtc5catalog}.]
    {\raisebox{0.2cm}{\includegraphics[trim=0cm 0cm 0cm 0.05cm,clip,width=0.435\textwidth]{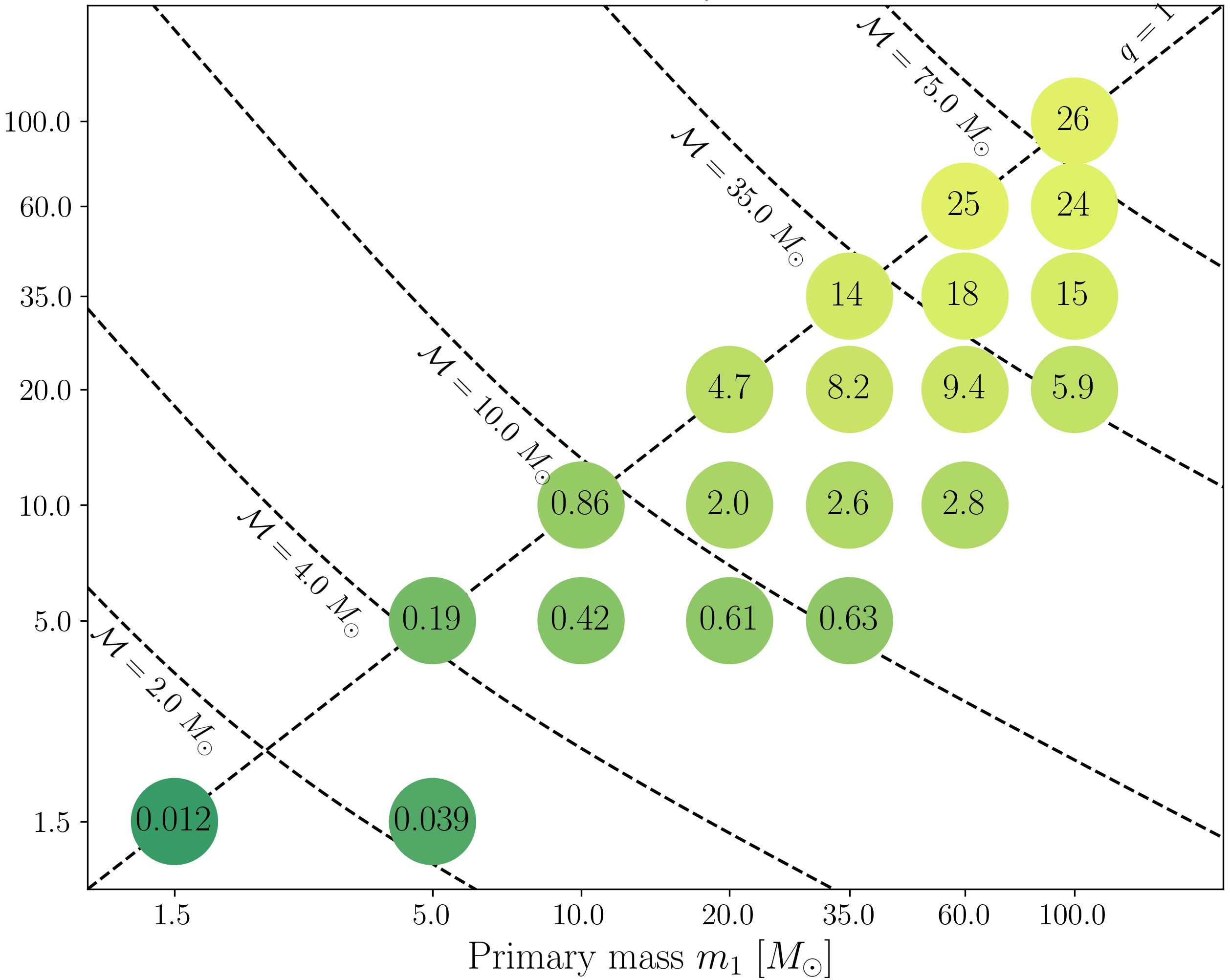}}}
	\caption{Sensitive hypervolume $\langle VT \rangle$ for O4b searches applying a threshold of FAR $< \unit[1]{yr^{-1}}$ 
    over the component mass parameter space. Color denotes the $\langle VT \rangle$ value, on the same log scale for both plots.  Data points from (b) correspond to the central points of log-normal distributions with widths 0.1 in logarithmic source mass.}
	\label{fig:VT_o4b}
\end{figure*}
For the delta-function population $\pi(\theta_1|\Lambda^*)$, the detection fraction can be written as
\begin{equation}
    \xi(\Lambda^*) = \int \pdet(\theta_\mathrm{int}^*, \theta_\mathrm{ext}, z, t) \, p(\theta_\mathrm{ext}) \, p(z) \, p(t) \, \mathrm{d} t \, \mathrm{d} z \, \mathrm{d} \theta_\mathrm{ext} \, ,
\end{equation}
and the hypervolume is then the total spacetime volume multiplied by the detection fraction, $\langle VT \rangle (\theta_\mathrm{int}^*) = VT_\mathrm{tot} \, \xi(\Lambda^*)$. 

Standard injection campaigns estimate the sensitive volume of the searches via the detection fraction as in  Equation~\eqref{eq:det_frac_gwpop}. 
In practice, rather than a delta function population which cannot be evaluated by importance sampling, 
narrow log-normal distributions centered at the fiducial mass points of interest are used \citep{gwtc4catalog, gwtc5catalog}.
However, with our analytic fit for $\mpdet(\theta_\mathrm{int}, z)$ 
based on the same FAR threshold for detection, we do not require a further Monte Carlo sum over injections to compute $\langle VT \rangle$: for a given $(m_{12}, s_{12z})$ the hypervolume can be integrated directly via 
\begin{equation}
 \langle VT \rangle = T \int_0^{z_\mathrm{max}} \mpdet(m_{12z}, s_{12z}, z) \, \dfrac{\mathrm{d} V_c}{\mathrm{d} z} \dfrac{\mathrm{d}z }{1+z}\, . 
\label{eq:VT_pdet}
\end{equation}
In practice we change variables via $p(d_L) = p(z) (\mathrm{d}d_L / \mathrm{d}z)^{-1}$ to evaluate the integral over luminosity distance. 
We consider
several combinations of (source frame) masses, following \citet{gwtc4catalog, gwtc5catalog}, which assess the sensitivity to BNS, BBH and NSBH systems; NS at $\unit[1.5]{M_\odot}$, BHs at $\unit[35]{M_\odot}$ (GW150914-like
systems \citep{GW150914, gwtc2.1}) and a variety of BHs covering a wider range
($\unit[5]{M_\odot}$, $\unit[10]{M_\odot}$, $\unit[20]{M_\odot}$, $\unit[60]{M_\odot}$ and $\unit[100]{M_\odot}$) \citep{KAGRA:2021vkt}. The effective spin is set to 0 for all fiducial points.
Figure~\ref{fig:VT_o4b} shows the resulting $\langle VT \rangle$ across the $m_1$ and $m_2$ parameter space 
computed from Equation~\eqref{eq:VT_pdet} using our $\mpdet$ model (a), and a comparison to 
LVK results (b).  

The two calculations do not represent exactly the same quantities, since our approach finds $\langle VT \rangle$ only at the central mass points, assuming exactly zero spin, while the reweighted injections approach requires specifying a population (narrow log-normal in masses and uniform in spin magnitudes with isotropic orientations) for each point. However, considering that the spin distributions peak at $\chieff=0$ and the widths of the log-normal mass distributions are 0.1, the results should be comparable. 
Most points agree to within $\sim\! 5$\%; 
there are some outliers, mostly systems with equal mass, but the larger discrepancies could be an artifact of how the injection reweighting is implemented, by normalizing a truncated log-normal over $m_2$ conditioned on $m_2<m_1$, while the $m_1$ distribution remains unchanged. Furthermore, the log-normals around points at highly unequal masses are expected to have higher uncertainty due to the sparsity of injections around such points; for several unequal-mass points no $\langle VT \rangle$ estimate is quoted, as the number of nearby injections is too low to obtain a reliable estimate.

\subsection{Hierarchical inference}\label{sec:hierarchical_inference}


While the approximate comparison above based on standard sensitivity measures supports that our fit is not strongly biased, in this section we validate it with a much more detailed comparison, using broad parameter-space BBH population models which have been employed for LVK results \citep{gwtc5pop}.  To investigate the astrophysical distribution of merging binaries, we perform full Bayesian hierarchical inference \citep{Loredo:2004nn,Mandel:2018mve,Vitale:2020aaz}, 
described by the likelihood of the observed collection of data $\{d_i\}$ under the assumption of a population model $\Lambda$
\begin{equation}
    p(\{d_i\}, N_{\rm obs}|\Lambda) \propto \prod_i^{N_{\rm obs}} \frac{\int {\rm d}\theta\ \mathcal{L}(d_i|\theta)\ p(\theta|\Lambda)}{\xi(\Lambda)}\, .
    \label{eq:likelihood_hierarchical}
\end{equation}
Here $\xi(\Lambda)$ is the detection fraction resulting from selection effects described in general by Equation~\eqref{eq:pdet_full_definition}, which we may estimate via Equation~\eqref{eq:det_frac_pdet} using the $\mpdet$ approximation;  
$\mathcal{L}(d_i|\theta)$ is the likelihood of individual events described by parameters $\theta$, and $p(\theta|\Lambda)$ is the population model. 

Although our $\mpdet$ model has been fitted to various injection datasets from O3 through O4b, for simplicity we choose to perform the comparison using the latest set of 94 events observed during O4b \citep{gwtc5catalog} satisfying the standard significance threshold, $\mathrm{FAR}<1\ \mathrm{yr}^{-1}$. 
We thus use the $\mpdet$ approximation fitted to injection results for this O4b run. 
From each event we extract posterior samples from the \texttt{NRSur7dq4} \citep{Varma:2019csw} waveform whenever possible, or else \texttt{IMRPhenom} \citep{Pratten:2020ceb}.

The astrophysical distribution $\Lambda$ is modeled phenomenologically by the \textsc{DEFAULT} models from \citet{gwtc5pop}:
\textsc{Broken Power Law + Two Peaks} in primary mass and \textsc{Power Law} in mass ratio,
\textsc{Gaussian Component Spins} in spin magnitude, a mixture between a Gaussian and an isotropic distribution for the spin tilt angle, and \textsc{Power Law} in redshift.
In the case of the spin tilt model, the Gaussian component aims to represent a fraction of preferentially aligned binaries, with the alignment angle left as a free parameter.
%
%
%
Further details about the models can be found in Appendix B.4 of \citet{gwtc5catalog}. 
Details of the priors we use for the inference are provided in Appendix~\ref{appendix:hierarchical}.
We make use of \texttt{GWPopulation} and \texttt{GWPopulation\_pipe} \citep{Talbot:2019okv,Talbot:2024yqw} to perform Bayesian hierarchical inference, with a maximum variance cut $\sigma^2_{\ln\mathcal{L}}=1$ on the likelihood variance estimator to guarantee likelihood convergence \citep{Talbot:2023pex}.

The detection fraction $\xi(\Lambda)$ is computed using the $\mpdet$ fit evaluated for a collection of samples over source intrinsic parameters and redshift. 
We opt to sample component masses following a Salpeter power law in primary mass \citep{Salpeter} and uniform in secondary mass conditioned on $m_2\leq m_1$.
Spins are drawn following an agnostic distribution: uniform in magnitude and isotropic in orientations. 
Finally, redshift is sampled uniformly in comoving volume and source-frame time, and converted to luminosity distance employing Planck2015 \textsc{TT+lowP+lensing+ext} cosmology \citep{planck}. 
More details of the sample distribution are provided in Appendix~\ref{appendix:mock_pdet}.

\begin{figure}[tbp]
    \centering
    \includegraphics[width=\linewidth]{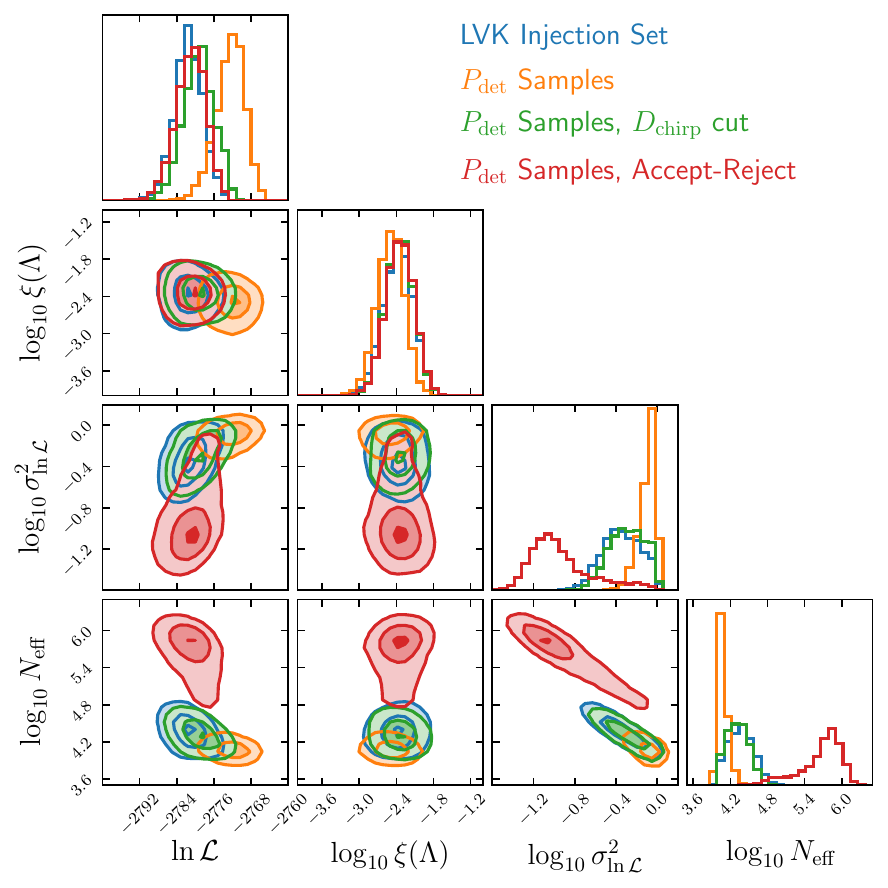}
    \caption{Hierarchical inference likelihood $\ln \mathcal{L}$, detection fraction $\xi(\Lambda)$, total log-likelihood variance $\sigma^2_{\ln\mathcal{L}}$ and effective number of samples $N_{\rm eff}$ for analyses using different Monte Carlo selection function estimates: (i) the LVK standard injection set, (ii) a set of $10^7$ samples with $\mpdet$ evaluated, (iii) a set of $10^7$ samples satisfying $\dchirp<1500\,\mathrm{Mpc}$, 
    and (iv) a set of $\sim\!10^7$ samples from rejection sampling using $\mpdet$. 
    }
    \label{fig:compare_bayesian_runs}
\end{figure}

We start by sampling a similar number of points as in O4a \citep{Essick:2025zed}, \textit{i.e.} $\sim\! 10^7$ samples.
In Figure~\ref{fig:compare_bayesian_runs} we compare the total variance of the Bayesian inference using LVK injections with importance sampling to our implementation with $\mpdet$ using this set of $10^7$ samples. 
Although we find a similar distribution of selection function values, the total variance is well above the LVK injection case, and is truncated by the maximum variance cut of $\sigma^2_{\ln\mathcal{L}}=1$. 
We also see a number of effective samples well below that obtained for LVK importance sampling.
We thus require a higher number of effective samples; we explore the possibility of drawing more initial samples, but compensating the computational burden by applying a cut to the samples eventually employed. 
Current LVK injection campaigns truncate the complete set of injections based on the optimal signal-to-noise ratio $\rho_{\rm opt}$, considering simulated events with $\rho_{\rm opt}<\rho_{\rm cut}$ to be undetectable \citep{Essick:2023toz}.
Furthermore, for the standard currently used Monte Carlo estimate, these missed injections make a  zero contribution to the sum in Equation~\eqref{eq:det_frac_gwpop}; thus only found injections need to be kept 
during the hierarchical inference, saving memory usage and computational load.

\begin{figure*}[ht!]
	\centering 
	\includegraphics[width=\linewidth]{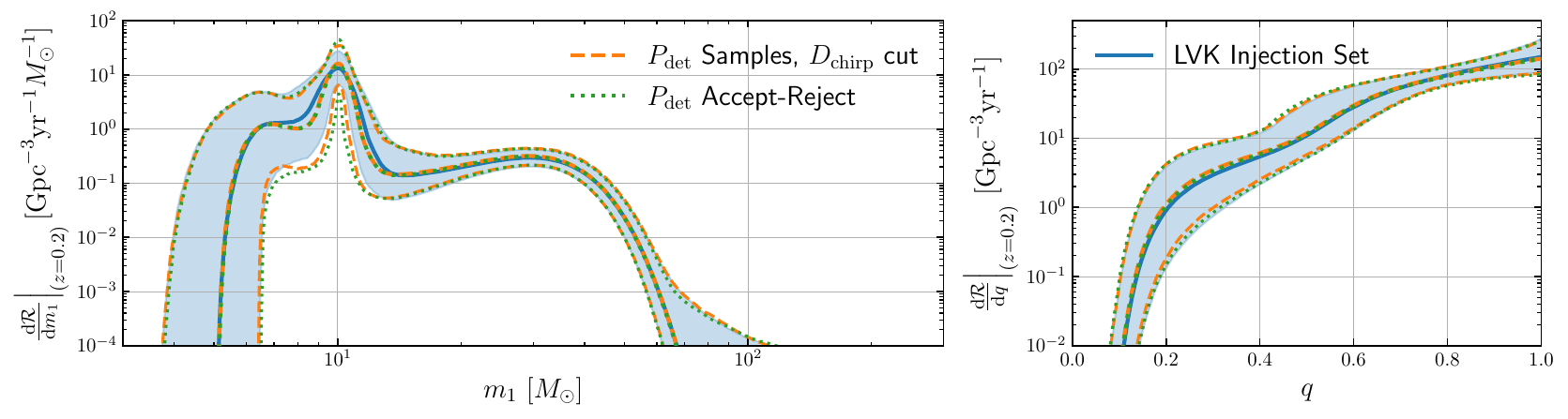}
	\caption{Differential merger rate as a function of primary mass (left) and mass ratio (right) evaluated at $z=0.2$, from population analysis of O4b observations.  We show the median and $90\%$ credible region for three different Monte Carlo selection function estimates: LVK injections (solid / shaded band); $\mpdet$ samples with a $\dchirp<1500\, \mathrm{Mpc}$ cut (dashed); samples selected by $\mpdet$ acceptance-rejection sampling (dotted).     
    }
	\label{fig:mass-rate}
\end{figure*}

To improve computational efficiency we first consider using the detector-frame chirp distance $\dchirp$ defined in Equation~\eqref{eq:dchirp}: 
we restrict our set to samples with $\dchirp < 1500\,\mathrm{Mpc}$, expecting that $\mpdet$ will make a negligible contribution to the Monte Carlo sum for higher values.
We then tune our sampling in order to yield a set of $\sim\! 10^7$ accepted samples after the $\dchirp$ cut; we find that approximately $3\times 10^7$ samples are needed before the cut. 
In Figure~\ref{fig:compare_bayesian_runs} we observe the improvement reached after introducing this cut; 
by drawing a factor 3 more samples without any extra computational expense in the inference 
we reach a total variance $\sigma^2_{\ln\mathcal{L}}$ which is not significantly truncated by the likelihood convergence constraint, and is comparable to that of the LVK injection set.

As a further computational improvement, we consider drawing samples using acceptance-rejection sampling, where a sample $\theta_i$ drawn is accepted with a probability $\mpdet(\theta_i)$. 
Accepted samples are then treated in the Monte Carlo sum in the same way as a found injection in LVK importance sampling, i.e.\ are given weight 1 (rather than $\mpdet$).
Under this sampling scheme we need to draw $\sim\!4\times10^9$ samples to eventually accept $\sim\!10^7$ samples.
With these augmented found injections we observe a substantial improvement in the total likelihood variance by one order of magnitude, and a number of effective samples close to two orders of magnitude higher. 
Recall that for runs depicted in Figure~\ref{fig:compare_bayesian_runs} the same number of Monte Carlo samples, $\sim\!10^7$, is used during population inference.

\begin{figure}[tbp]
	\centering 
	\includegraphics[width=\linewidth]{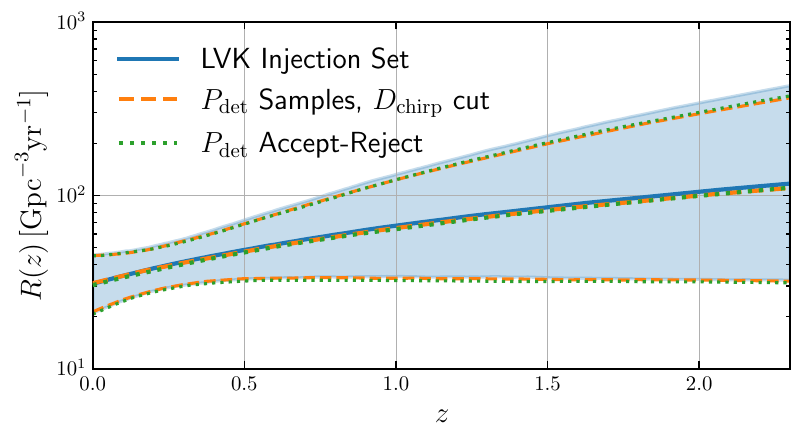}
	\caption{Merger rate evolution with redshift, from population analysis of O4b observations. 
    Analysis details are as in Figure~\ref{fig:mass-rate}.
    }
	\label{fig:z-rate}
\end{figure}

These diagnostics for convergence of Bayesian inference 
are comparable to or improve on standard LVK injections for the $\dchirp$ cut and rejection sampling cases: thus for these, we compare the astrophysical distributions of event-level parameters resulting from our models of mass, spin and redshift. 
Whenever the differential rate $\mathrm{d}\mathcal{R}/\mathrm{d}\theta$ is shown, we evaluate at redshift $z=0.2$, where the rate is best constrained (see Figure~\ref{fig:z-rate}).
Otherwise, we show the Posterior Population Distribution (PPD) by evaluating posterior samples from the hyperparameter population $\Lambda$ to obtain $p(\theta|\Lambda)$.

In Figure~\ref{fig:mass-rate} we show the differential merger rate as a function of primary mass or mass ratio. 
Along the primary mass range we find close overall agreement. 
As this inference was performed using only O4b data, these distributions cannot be directly compared to \citet{gwtc5pop} which uses the entire data set from O1 onwards. 
In particular, the width of the second Gaussian peak is inferred to be close to its prior maximum value; this may be expected given the complexity of the model, with many partially degenerate parameters, such that some cannot be narrowly constrained using a restricted amount of data.

\begin{figure*}[ht!]
	\centering 
	\includegraphics[width=0.9\linewidth]{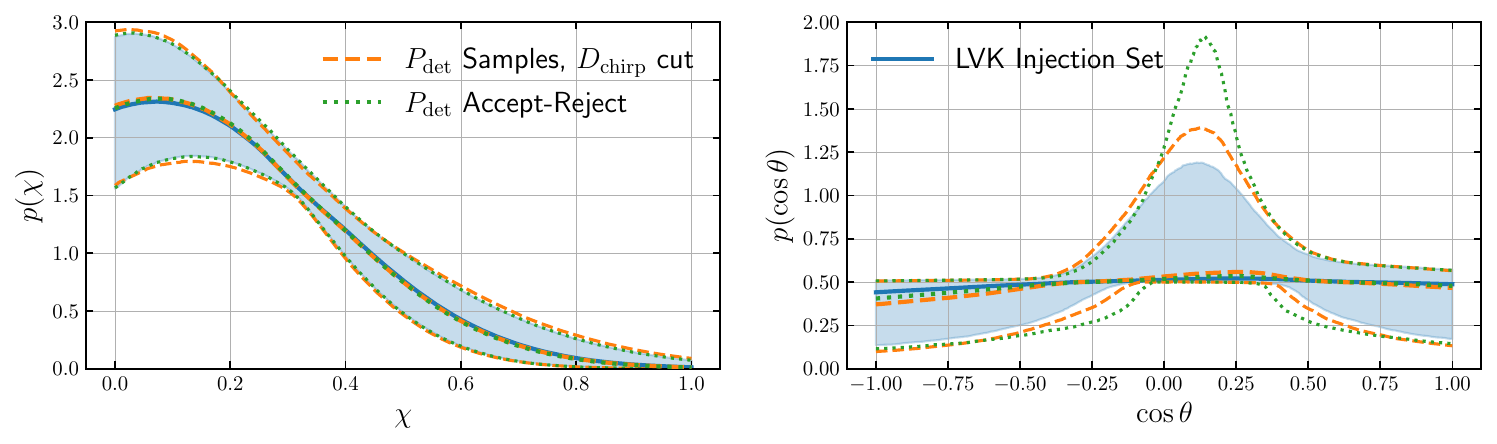}
	\caption{Posterior population distributions for the spin magnitude and spin orientation models, from population analysis of O4b observations.
    Analysis details are as in Figure~\ref{fig:mass-rate}. 
    }
	\label{fig:spin-pdf}
\end{figure*}
We show the spin magnitude and spin tilt distributions constrained by our population model in Figure~\ref{fig:spin-pdf}. 
We again observe general agreement in the spin magnitude distribution, while the spin orientation distribution shows greater variation, which is related to the height and width of the Gaussian model component.
\begin{figure}[tbp]
	\centering 
	\includegraphics[width=\linewidth]{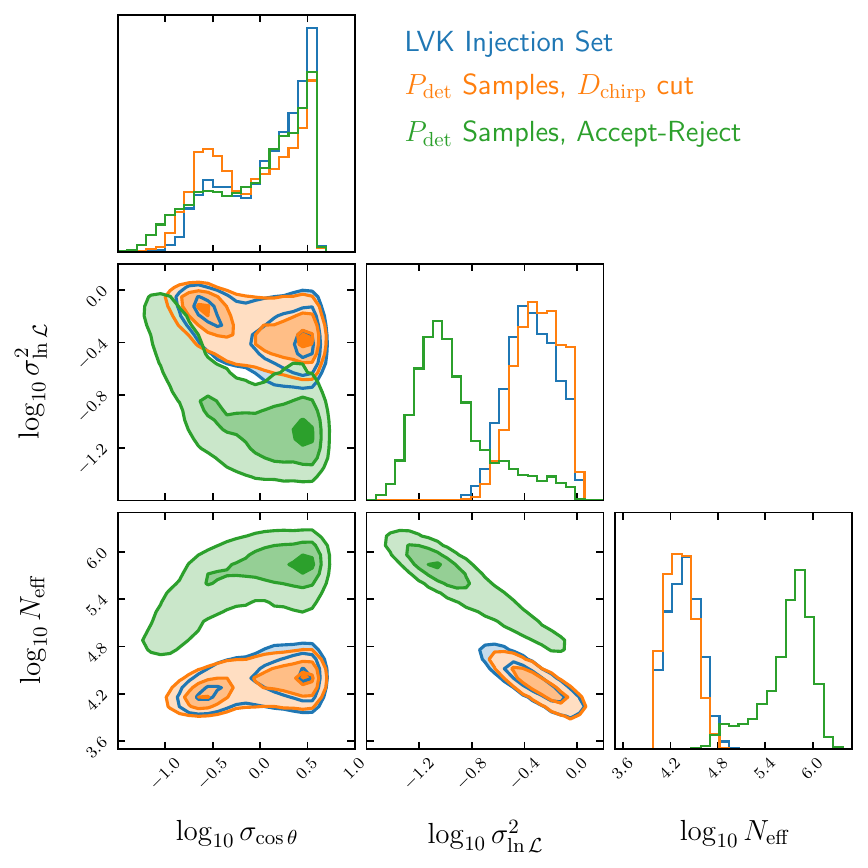}
	\caption{
    Posterior samples of the Gaussian width $\sigma_{\cos\theta}$ component for the mixture model in spin tilts, together with the total variance $\sigma^2_{\ln\mathcal{L}}$ and number of effective samples $N_{\rm eff}$.
    }
	\label{fig:costheta_corner}
\end{figure}
The range of values for the Gaussian width $\sigma_{\cos \theta}$ accessible to inference may be limited by the likelihood variance cut (see for instance Figure~\ref{fig:costheta_corner}), thus we may expect results here to differ based on varying precision of the $\xi(\Lambda)$ estimate between methods; the corresponding spin hyperparameter posteriors are shown in  Appendix~\ref{appendix:hierarchical}. 
Note that such peaks away from aligned spins ($\cos\theta = 1$) may be spurious, i.e.\ may arise from random fluctuations and/or from a mismatch between the spin model and the (unknown) true distribution \citep{Wolfe:2026meb, Wolfe:2026pjn, Vitale:2025lms}; this does not imply that the inference itself is inaccurate, only that the model used may be insufficiently flexible. 



Finally in Figure~\ref{fig:z-rate} we show the merger rate evolution from our simple \textsc{Power Law} model, finding a good agreement between both analyses; in particular the merger rate is best measured around $z=0.2$.

As shown in these population results, our $\mpdet$ approximant can be employed within a standard Bayesian framework to measure the astrophysical distribution of binary parameters such as mass, spin or redshift; the results are consistent with the same analysis carried out with the standard practice using injection sets. 
Moreover, we are able to reduce Monte Carlo variance in the inference by combining $\mpdet$ evaluation with an additional sampling strategy such as a $\dchirp$ cut or rejection sampling.
The main differences in the posterior population distributions are found for the spin tilts, where inference may be significantly restricted by variance cuts related to the selection function; the remaining inferred distributions are in good agreement with the LVK standard injection-based method.\footnote{Recall that this analysis only uses O4b data, and therefore cannot be fully compared to LVK results using candidates and sensitivity estimates over the cumulative data from O1 to O4b \citep{gwtc5pop}.}

\section{Discussion}\label{sec:discussion}

In this paper we have presented an improved analytical model of the probability of detection of CBC mergers for the LIGO-Virgo-KAGRA O4 observing run. We updated the mass and spin dependence of $\mpdet$ derived previously in \citetalias{anapdet} for O3, as well as correcting a previous error in the calculation of $N_\mathrm{exp}$ in the likelihood. Results were validated by comparing cumulative distributions of the found injections, sensitive time-volume estimates $\langle VT \rangle$ and full hierarchical inference for O4b data. We fitted $\mpdet$ to all O1, O2, O3, O4a and O4b sensitivity with new models for the maximum search efficiency and the sensitive distance; all such fits can be used straightforwardly through a python package publicly available at \url{https://github.com/AnaLorenzoMedina/cbc_pdet}.  We give some example code in Appendix~\ref{appendix:example}.  


Compared to semi-analytic SNR methods, our approach to estimate $\mpdet$ doesn't rely on idealized noise assumptions, instead fitting directly to search pipeline results, and it provides a single continuous function for each observing run that can be evaluated analytically in terms of distance, masses and aligned spins. 
Although we cannot directly constrain the behavior of $\mpdet$ in the high-mass, high-distance limit due to the absence of injections, mock injections covering a far broader range than the catalog showed $\mpdet$ consistently falling to near-zero values outside the fitted domain. 
As mentioned in Section~\ref{sec:methods}, since our $\mpdet$ model describes the probability of detection marginalizing over extrinsic angular parameters, we do not need a further Monte Carlo integral over them. That is particularly useful for population studies where the extrinsic parameters may not be of astrophysical interest, and thus are marginalized over. In this way, we can reduce the number of samples needed to achieve a certain precision in the detection fraction estimation, as compared to alternative $\pdet$ approximants. 

The comparison against standard injection reweighting methods validates our model. Sensitive time-volume estimates computed with our $\mpdet$ are in good agreement with LVK estimates for the first and second part of the fourth observing run. Full Bayesian hierarchical inference on O4b data using GWTC-5.0 population models also reproduces LVK results, demonstrating that our analytical fit of the selection function can be used as a replacement for standard injection reweighting in population analyses. Furthermore, by optimizing the sets of samples used in inference, either through cuts in certain observables such as the chirp distance, or by using Acceptance-Rejection sampling, we can improve the statistical performance of Monte Carlo estimation of selection bias, as measured by the total likelihood variance $\sigma^2_{\ln\mathcal{L}}$ and the effective number of samples $N_{\rm eff}$. 

\section{Acknowledgments}
The authors thank Colm Talbot for technical assistance with GWPopulation, and the LVK Rates \& Populations working group for helpful discussions. 
TD and ALM acknowledge support from the
grant PID2024-160643NB-I00 of the Ministerio de Ciencia, Innovaci{\'o}n y Universidades and Agencia Estatal de Investigaci{\' o}n, from Mar{\' i}a de Maeztu grant CEX2023-001318-M funded by MICIU/AEI/10.13039/501100011033, and from Grant ED431F 2025/04 of the Galician Conselleria de Educacion, Ciencia, Universidades e Formacion Profesional. 
DBM acknowledges financial support through the grant PID2023-152501NB-I00 of Spanish MICIU/AEI, and is partially supported by the Spanish Gravitational Wave Network (REDONGRA), a Strategic Network (RED2024-153735-E) funded by the Agencia Estatal de Investigaci{\' o}n del Ministerio de Ciencia, Innovaci{\' o}n y Universidades (MICIU/AEI/10.13039/501100011033). This material is based upon work supported by NSF's LIGO Laboratory which is a major facility fully funded by the National Science Foundation. The authors are also grateful for computational resources provided by the LIGO Laboratory and supported by National Science Foundation Grants PHY-0757058 and PHY-0823459.

\appendix{}

\section{Using the fit}\label{appendix:example}

In this section we describe how to use the python implementation of $\mpdet$ for given source parameters. Once the repository \url{https://github.com/AnaLorenzoMedina/cbc_pdet} is cloned and the python package installed, the estimator can be directly imported and evaluated with an API following the next example:
\begin{lstlisting}
import numpy as np
from cbc_pdet.pdet_api import PdetEstimation as pdet

# Dictionary with the settings of the fit
mdict = {'observing_run':'o4', 
         'sources':'all', 
         'thr_far':1,
         'dmid_fun':'Dmid_mchirp_mixture_logspin_corr', 
         'emax_fun':'emax_gaussian_fixed'
         }
estimation = pdet(method_dict=mdict)

# Using source frame masses
param_dict = {'d_lum':np.array([1000, 3000]),
              'mass1':np.array([70, 80]),  
              'mass2':np.array([50, 40]),  
              'chi_eff':np.array([0.8, 0])
              }

#Using redshifted masses
param_dict = {'d_lum':np.array([1000, 3000]),
              'mass1_det':np.array([70, 80]),  
              'mass2_det':np.array([50, 40]),  
              'chi_eff':np.array([0.8, 0])
              }

# Array with the probabilities
pdet_values = estimation.predict(param_dict)
\end{lstlisting}

One can either use the luminosity distance or the redshift by default in \lstinline{param_dict}. However, the estimator needs both the luminosity distance \lstinline{d_lum} and the redshift \lstinline{z} (or redshifted masses \lstinline{mass1_det}, \lstinline{mass2_det}) in order to compute $\mpdet$. If one of them is missing it will convert one to the other using the default cosmology, which can also be modified as an extra entry in \lstinline{param_dict}: 
\begin{lstlisting}
import numpy as np
from cbc_pdet.pdet_api import PdetEstimation as pdet

# Dictionary with the cosmology for the conversion of luminosity distance to redshift
your_cosmo_parameters = {'name':'FlatLambdaCDM',
                         'H0':67.9, 
                         'Om0':0.3065}

mdict = {'observing_run':'o4', 
         'sources':'all', 
         'thr_far':1,
         'dmid_fun':'Dmid_mchirp_mixture_logspin_corr', 
         'emax_fun':'emax_gaussian_fixed'
         }

# Include the cosmology in the estimator
estimation = pdet(method_dict=mdict,
                  cosmo_parameters=your_cosmo_parameters)

param_dict = {'d_lum':np.array([1000, 3000]),
              'mass1':np.array([70, 80]),  
              'mass2':np.array([50, 40]),  
              'chi_eff':np.array([0.8, 0])
              }

pdet_values = estimation.predict(param_dict)
\end{lstlisting}

This choice was meant to make sure the luminosity distance and the redshift are consistent with the right cosmology. However, when computing $\mpdet$ for a very large number of points the $d_L$ / $z$ conversion can become computationally expensive, so it is advised to use either luminosity distance and redshifted masses or add also a \lstinline{z} entry to \lstinline{param_dict}, for which you need to add an extra argument in the estimator: \lstinline{estimation = pdet(method_dict=mdict, override_redshift=True}).

\section{Cumulative distributions of found injections}\label{appendix:cdfs}

\begin{figure}[h]
	\centering 
    \includegraphics[width=\linewidth]{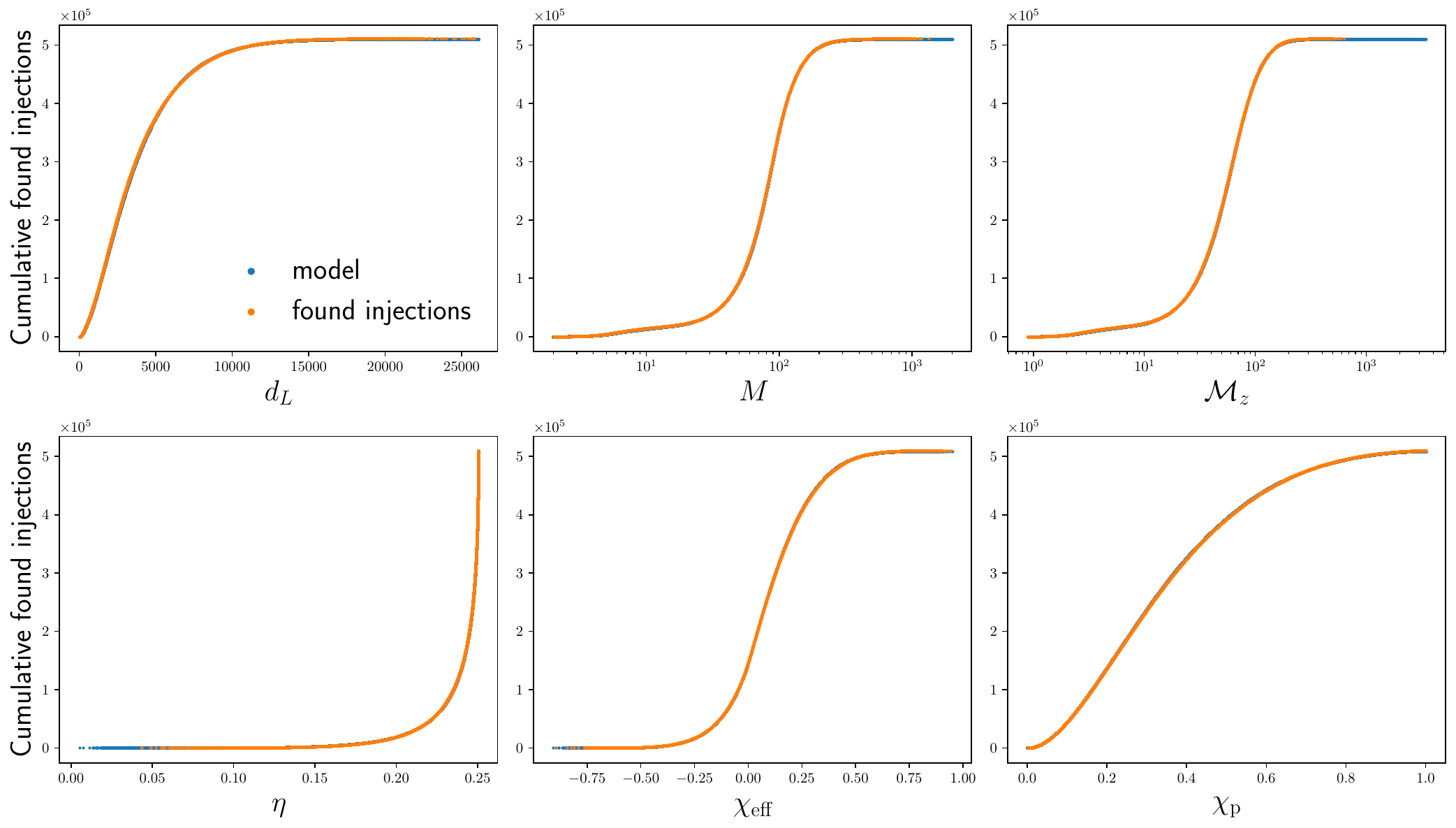}
	\caption{O4b cumulative found injections from GWTC-5.0 data (orange) and the predicted cumulative detection count from our $\mpdet$ fit (blue), plotted over luminosity distance, source frame total mass, detector frame chirp mass, symmetric mass ratio, effective spin and precessing spin. 
    }
	\label{fig:cdfs_o4b}
\end{figure}

In Figure~\ref{fig:cdfs_o4b} we provide the cumulative distributions and cumulative counts of O4b recovered injections over luminosity distance, total mass, redshifted chirp mass, symmetric mass ratio, effective and precessing spin. As discussed in the main text, we find that the distribution and number of found injections obtained with our selection function estimation $\mpdet$ match the actual found injections from GWTC-5.0, validating our model choices. We also include the comparison over precessing spin, which indicates that $\chi_\mathrm{p}$ has little overall effect on detectability; thus, it is not crucial to explicitly model precession to obtain an accurate estimate for the selection function. 
%
%
%

\section{Statistical uncertainty}\label{appendix:bootstraps}

\begin{figure}[tbp]
	\centering
	\hspace*{-0.4cm}
	\subfigure[Uncertainty in the dependence of $\dmid$ on $M_z$, for various fixed $\eta$ values.]{\includegraphics[width=0.33\textwidth]{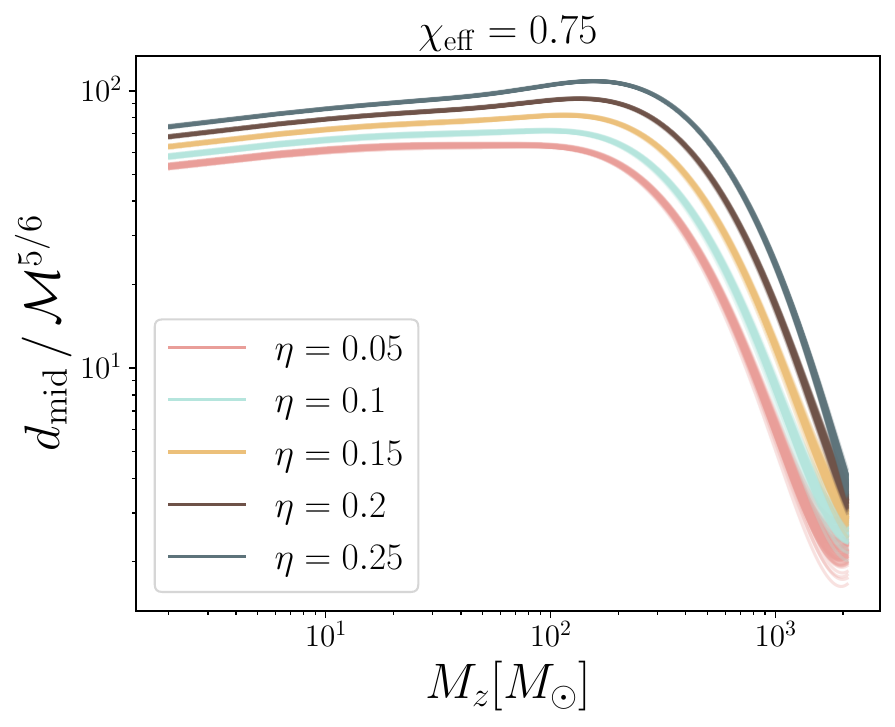}}
    \subfigure[Uncertainty in the dependence of $\dmid$ on $\chi_\mathrm{eff}$, for various fixed $M_z$ values.]
    {\includegraphics[width=0.33\textwidth]{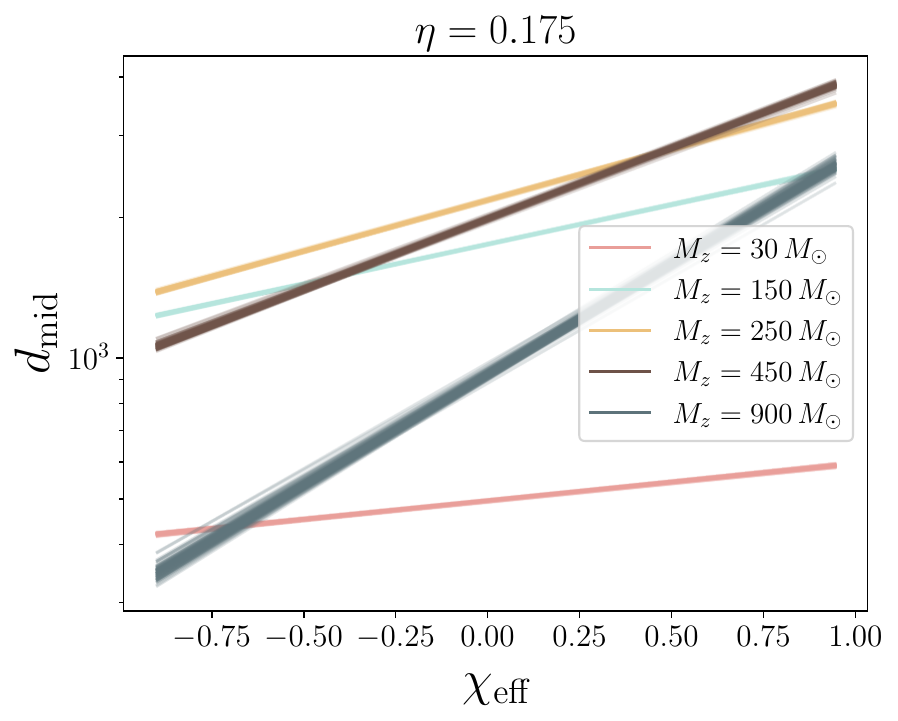}}
    \subfigure[Uncertainty in $\emax(M_z)$.]{\includegraphics[width=0.32\textwidth]{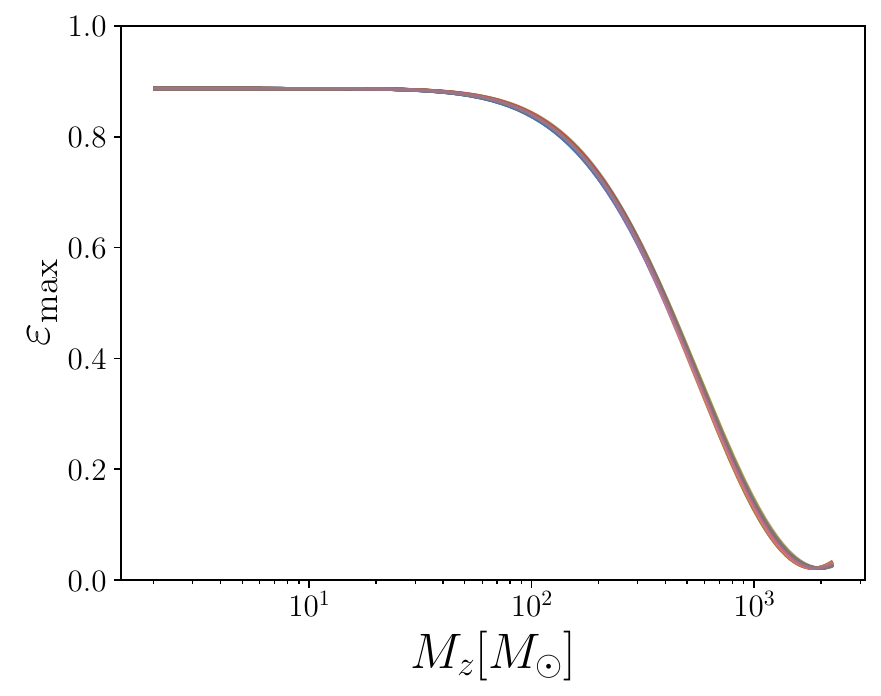}}
	\caption{Uncertainty in $\mpdet$ functional dependence: each plotted line represents one of 100 bootstrap resampled analyses.}
	\label{fig:dmid_emax_boots}
\end{figure}

In the main text we present results of the fit of $\mpdet$ to the original injection campaign for O4b. To quantify its statistical uncertainty, we repeat the fit $n=100$ times on bootstrap resamples of the original injection sets (both the usual injections and the pre-hopeless SNR cut samples), i.e., sets of the same size drawn with replacement from the original ones. Figure~\ref{fig:dmid_emax_boots} shows the resulting uncertainty estimates in the parameters of the sigmoid, $\dmid$ and $\emax$, over detector frame total mass and effective spin. Although uncertainty bands are somewhat wider at the highest masses, uncertainties remain generally small across the parameter space.

\section{Monte Carlo sample sets for hierarchical inference}\label{appendix:mock_pdet}

The distributions from which we draw samples to estimate $\xi(\Lambda)$ 
are described in Table~\ref{tab:priors-pdet}:
component masses $m_1$ and $m_2$ are drawn from a power law distribution with a Salpeter-like spectral index ($\alpha = -2.35$) \citep{Salpeter} and a conditional uniform distribution, respectively, with $m_2$ restricted to $m_2\leq m_1$. 
The spin magnitudes $\chi_1$, $\chi_2$ are drawn uniformly, while the spin tilt angles $\theta_1$, $\theta_2$ follow a sinusoidal distribution, corresponding to an isotropic distribution of spin orientations. 
The spin azimuthal angles $\phi_1$, $\phi_2$ are drawn uniformly over $[0, 2\pi]$ with periodic boundary conditions.
Finally, the redshift is sampled uniformly in comoving volume and source-frame time and transformed into luminosity distance $d_L$ samples using the Planck2015 \textsc{TT+lowP+lensing+ext} cosmology \cite{planck}.
\begin{table}[h]
    \centering
    \begin{tabular}{lll}
        \hline\hline
        Parameter & Distribution & Range \\
        \hline
        $m_1$ & Salpeter Power law ($\alpha = -2.35$) & $[3, 200]\ M_\odot$ \\
        $m_2$ & Uniform (conditional on $m_2 \leq m_1$) & $[3, 200]\ M_\odot$ \\
        $\chi_1$, $\chi_2$ & Uniform & $[0, 0.99]$ \\
        $\theta_1$, $\theta_2$ & Sinusoidal & $[0, \pi]$ \\
        $\phi_1$, $\phi_2$ & Uniform (periodic boundaries) & $[0, 2\pi]$ \\
        $d_L$ & Uniform in $V_{\rm c}$ and $t_{\rm source}$ & $[10, 30\,000]$ Mpc \\
        \hline\hline
    \end{tabular}
    \caption{Sampling distributions used to generate the set of mock parameter draws for computing the detection fraction $\xi(\Lambda)$ in Eq.~\eqref{eq:det_frac_pdet}.}
    \label{tab:priors-pdet}
\end{table}

With these distributions as a starting point, we then downsample the draws using criteria detailed in Section~\ref{sec:hierarchical_inference} to reduce the computational cost of inference.  We either apply a threshold in detector-frame chirp distance $\dchirp<1500\,\mathrm{Mpc}$, or use Acceptance-Rejection sampling based on the detection probability of the sample.
The accepted population used for inference then differs from the original distribution due to these constraints.

\section{Hierarchical Bayesian inference priors and posteriors}\label{appendix:hierarchical}

Below we describe the prior distributions for the model hyperparameters used in the Hierarchical Bayesian inference.  
These choices reflect those of the \textsc{Default} models in \citet{gwtc5pop}, but with a small change: 
we set the component mass boundaries to $(3,200)\, \Msun$ (instead of $(3,300)\, \Msun$), motivated by the fact that the lightest event analized is GW241109\_115924 $m_2=5.14^{+0.90}_{-1.26}\, \Msun$, while the heaviest event is GW241230\_233618 $m_1=68^{+17}_{-14}$.

\begin{figure}[tbp]
	\centering
	\subfigure[\textsc{Broken Power Law} hyperparameters of the \textsc{Default} mass model.]{\includegraphics[width=0.53\linewidth]{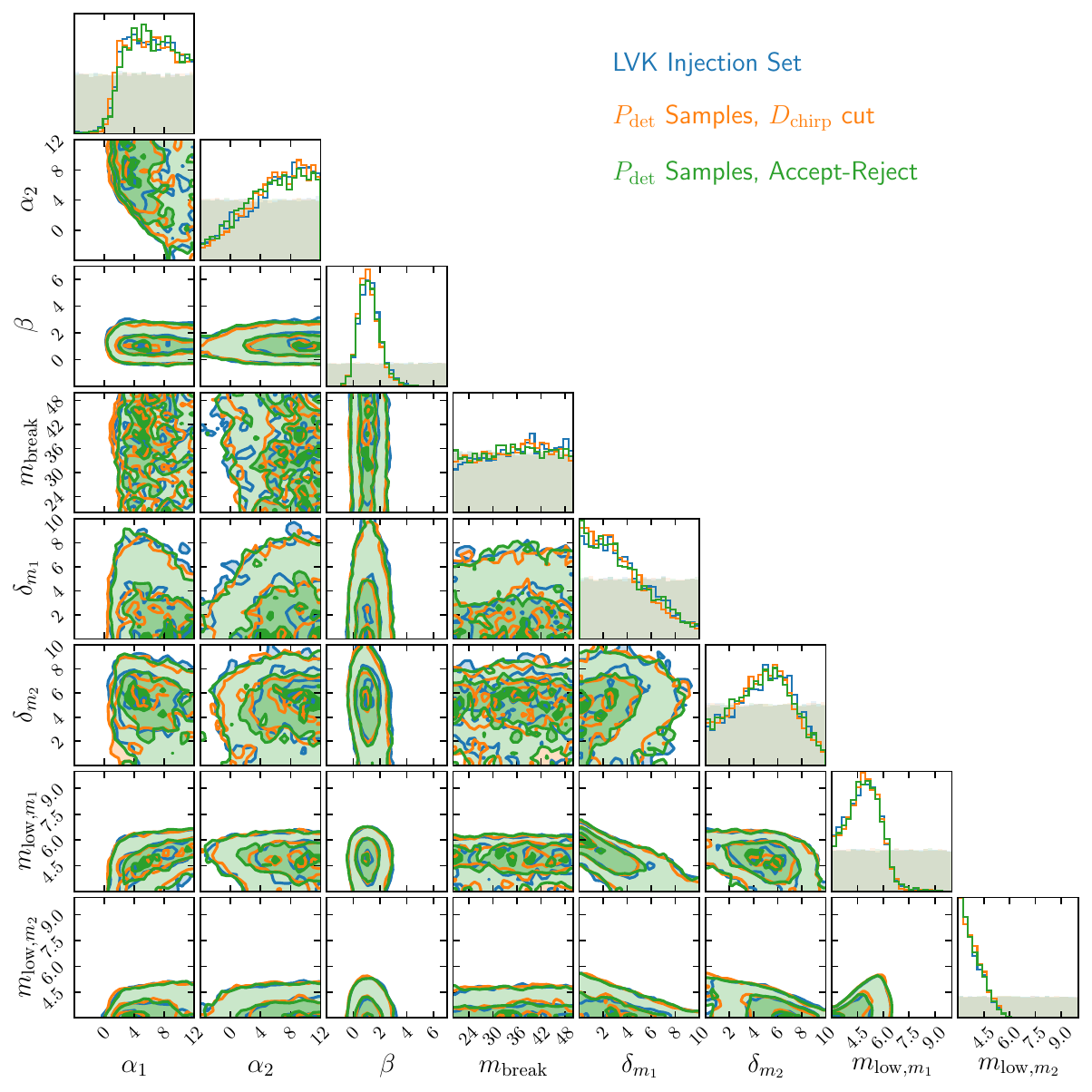}}
	\hspace{0.2cm}
    \subfigure[\textsc{Two Peaks} hyperparameters of the \textsc{Default} mass model.]
    {\includegraphics[width=0.43\linewidth]{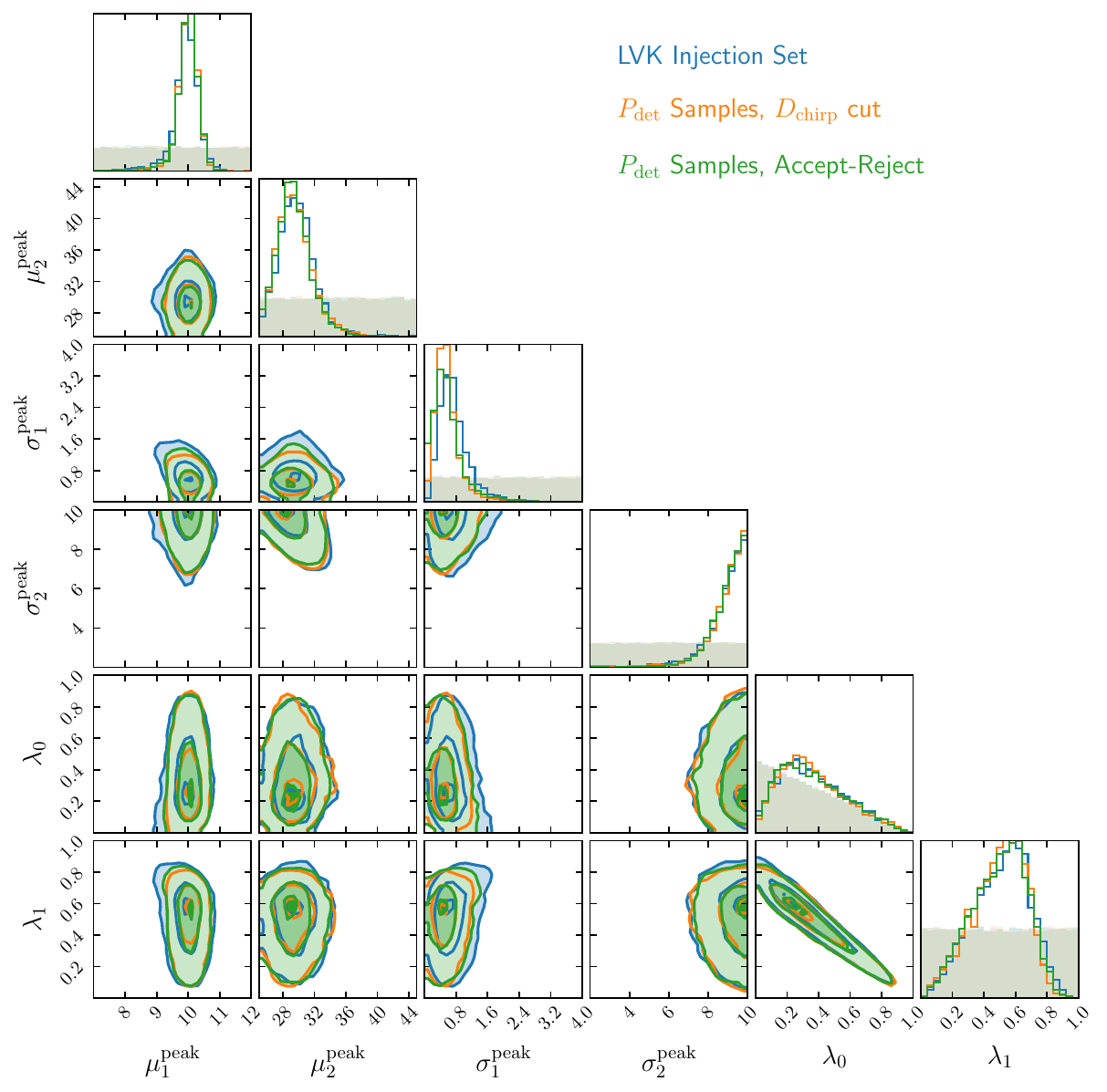}}
	\caption{\textsc{Broken Power Law + Two Peaks} hyperparameter corner plot for the different cases studied. Shaded regions represent the prior while solid lines stand for the posterior distributions.
    }
	\label{fig:corner_mass}
\end{figure}

\begin{figure}[tbp]
	\centering
	\subfigure[\textsc{Gaussian Component Spins} hyperparameters of the \textsc{Default} spin model.]{\includegraphics[width=0.6\linewidth]{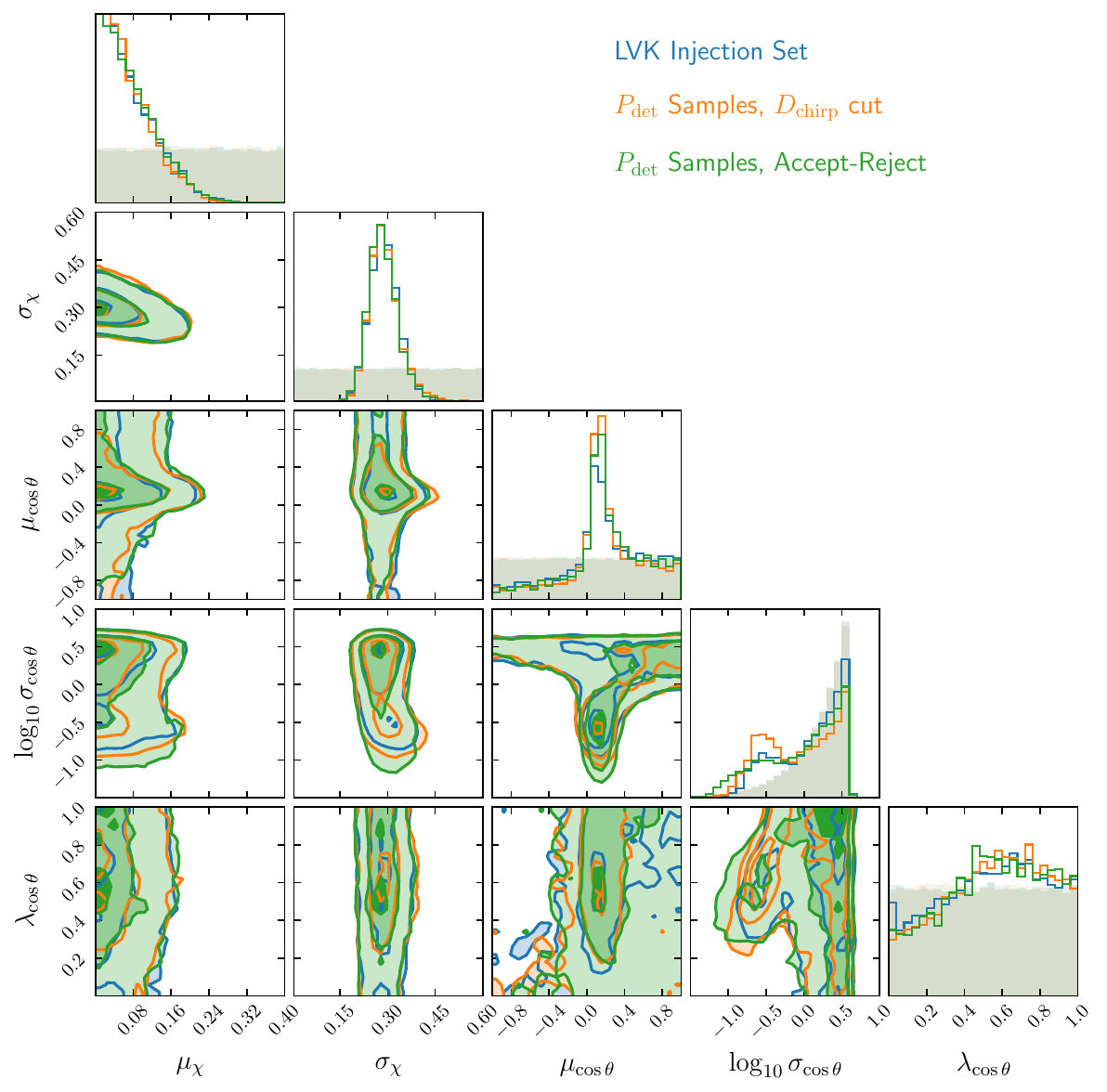}}
	\hspace{0.3cm}
    \subfigure[\textsc{Power Law} hyperparameters of the \textsc{Default} redshift model. Also the derived merger rate is plotted.]
    {\includegraphics[width=0.35\linewidth]{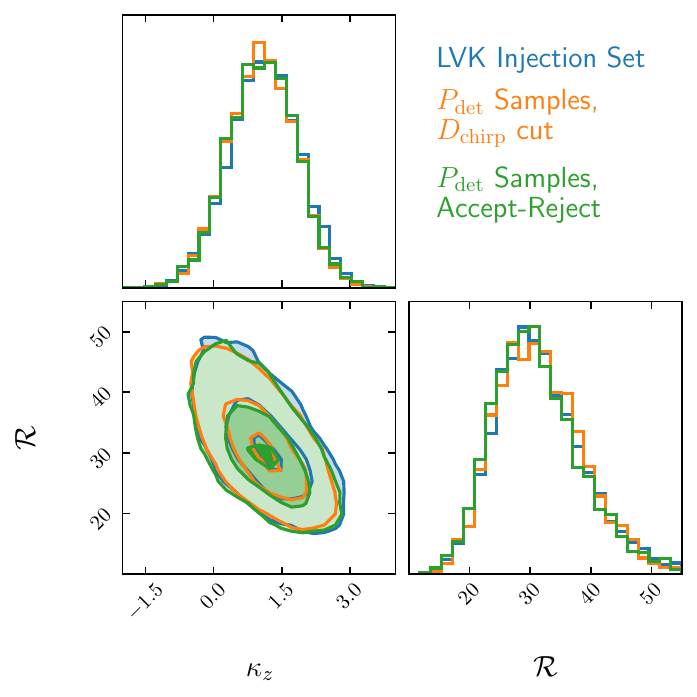}}
	\caption{Hyperparameter corner plot for the different cases studied in the spin and redshift models. Shaded regions represent the prior while solid lines stand for the posterior distributions.}
	\label{fig:corner_spin_redshift}
\end{figure}

Additionally, we present posterior corner plots corresponding to 3 different runs analyzed: first a reference inference using the LVK injection set in a standardized workflow similar to that used for collaboration results; second using 
$\mpdet$ values for samples which satisfy $\dchirp<1500\ \mathrm{Mpc}$ (with $\sim\! 10^7$ accepted samples); and third using an augmented found injection set produced by acceptance-rejection sampling using $\mpdet$, again ensuring $\sim\! 10^7$ accepted samples. 
Figures~\ref{fig:corner_mass},~\ref{fig:corner_spin_redshift} summarize the hyperparameter posteriors while also showing the priors. 

In the only case with notable differences between analyses, the spin tilt Gaussian width $\sigma_{\cos \theta}$ shown in Fig.~\ref{fig:corner_spin_redshift} (a), the results suggest that $\mpdet$-based rejection sampling is able to explore a hyperparameter region at smaller width, while this is effectively inaccessible for importance sampling of standard LVK injections due to a lower effective sample size. 

\begin{table}[h]
\centering
\begin{tabular}{ccc}
\hline\hline
Parameter & Description & Prior \\
\hline
$\alpha_1$ & {Power-law index} of 1st primary-mass power law & U$(-4, 12)$ \\
$\alpha_2$ & {Power-law index} of 2nd primary-mass power law & U$(-4, 12)$ \\
$m_{\rm break}$ & {Power-law break} location & U$(20, 50)$ \\
$\mu_1$ & Location of the first peak & U$(5, 20)$ \\
$\sigma_1$ & Width of the first peak & U$(0,10)$ \\
$\mu_2$ & Location of the second peak & U$(25, 60)$ \\
$\sigma_2$ & Width of the second peak & U$(0,10)$ \\
$m_{\rm 1, low}$ & Lower edge of taper function & U$(3, 10)$ \\
$\delta_{\rm m,1}$ & Mass range of low mass tapering & U$(0,10)$ \\
$\lambda_0, \lambda_1$ & Mixing fractions between power law and peaks & ${\rm Dir}(\mathbf{\alpha}=(1,1,1))$ \\
$m_{\rm high}$ & Maximum mass for distribution, which is fixed to $m_{\rm high} = 200\,\Msun$ & $200\,\Msun$ \\
\hline
$\beta_q$ & Power-law index of mass-ratio power law & U$(-2,7)$ \\
$m_{\rm 2, low}$ & Lower edge of taper function in $m_2$ & U$(3, m_{\rm 1, low})$ \\
$\delta_{\rm m,2}$ & Mass range of low-mass tapering in $m_2$ & U$(0,10)$ \\
\hline
\end{tabular}
\caption{Summary of the default mass model parameters and priors. $U(a,b)$ denotes a uniform distribution in the range $[a,b]$, while ${\rm Dir}(\mathbf{\alpha}=(1,1,1))$ means a Dirichlet distribution of dimension 3.}
\label{tab:bpl2pk_parameters}
\end{table}

\begin{table}[h]
\centering
\begin{tabular}{ccc}
\hline\hline
Parameter & Description & Prior \\
\hline
$\mu_\chi$ & Location of the $\chi$ distribution & U($0$, $1$) \\
$\sigma_\chi$ & Width of the $\chi$ distribution & U($0.005$, $1$) \\
$\mu_t$ & Location of the Gaussian component of the $\cos\theta$ distribution & U($-1$, $1$) \\
$\sigma_t$ & Width of the Gaussian component of the $\cos\theta$ distribution & U($0.01$, $4$) \\
$\zeta$ & Fraction in the Gaussian component of the $\cos\theta$ distribution & U($0$, $1$) \\
\hline
$\lambda_z$ & Power-law index on comoving merger rate evolution & U($-10, 10$) \\
\hline
\end{tabular}
\caption{Summary of default model parameters for spin magnitudes, tilt angles and redshift. 
}
\label{tab:def_bbh_spin_priors}
\end{table}



\section{O4a (GWTC-4.1) fitted model}\label{appendix:o4a}

\begin{figure}[tbp]
	\centering
	{\includegraphics[width=0.6\linewidth]{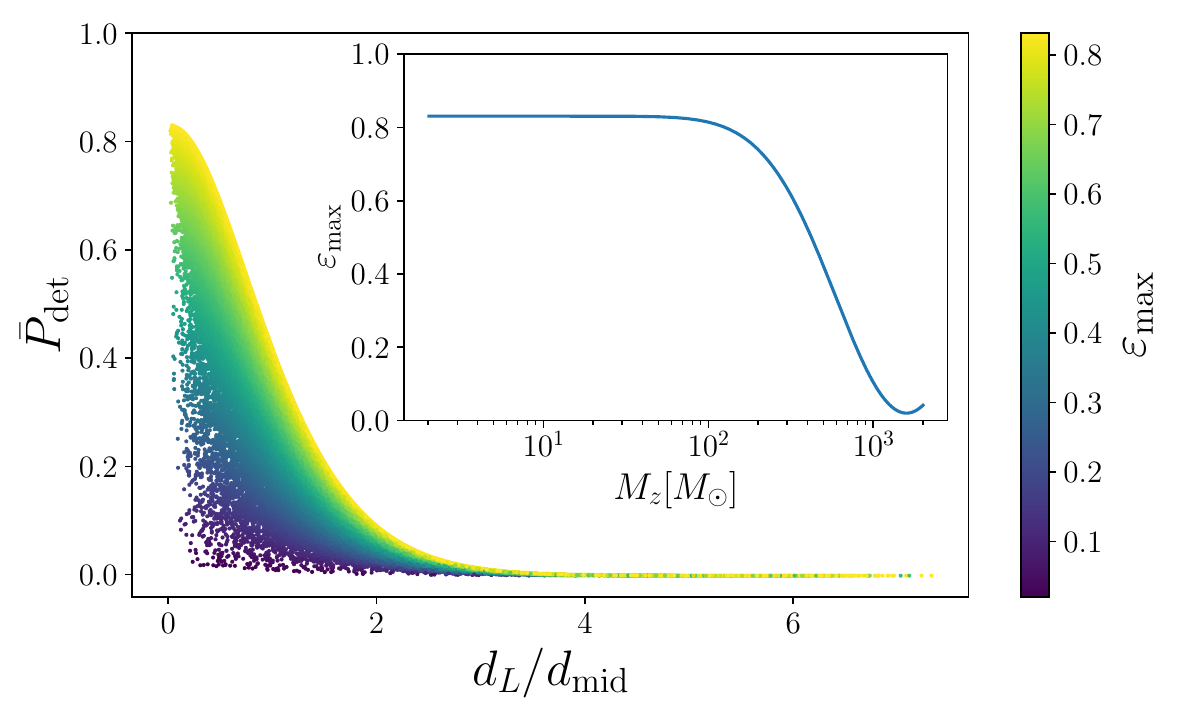}}
    \\
    {\includegraphics[width=0.48\textwidth]{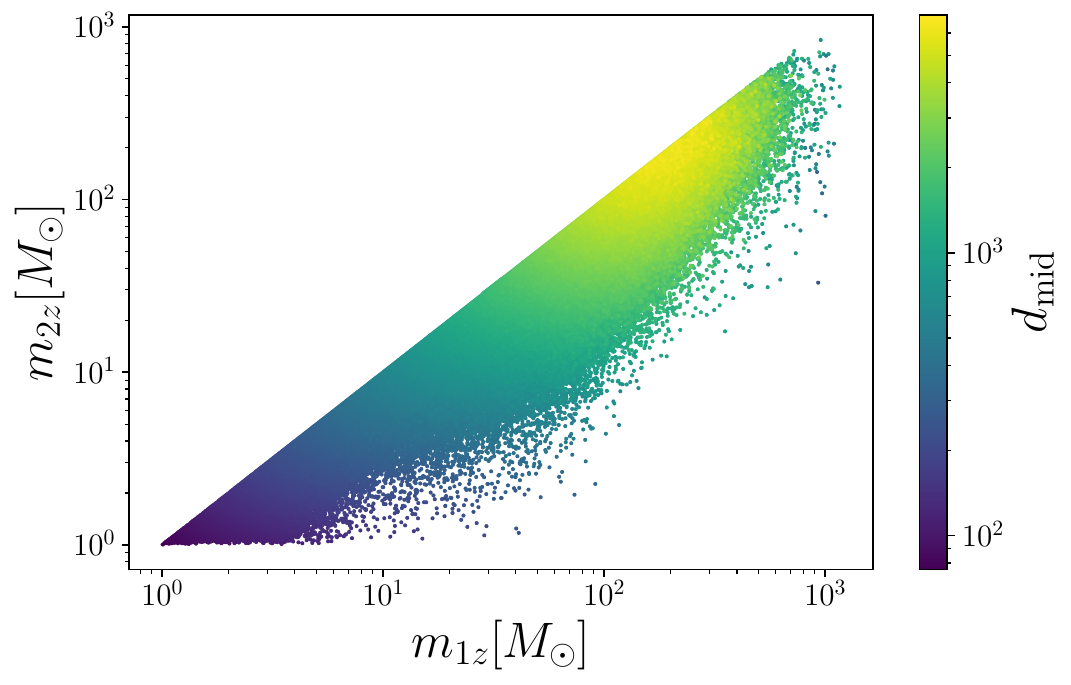}}
    {\includegraphics[width=0.5\textwidth]{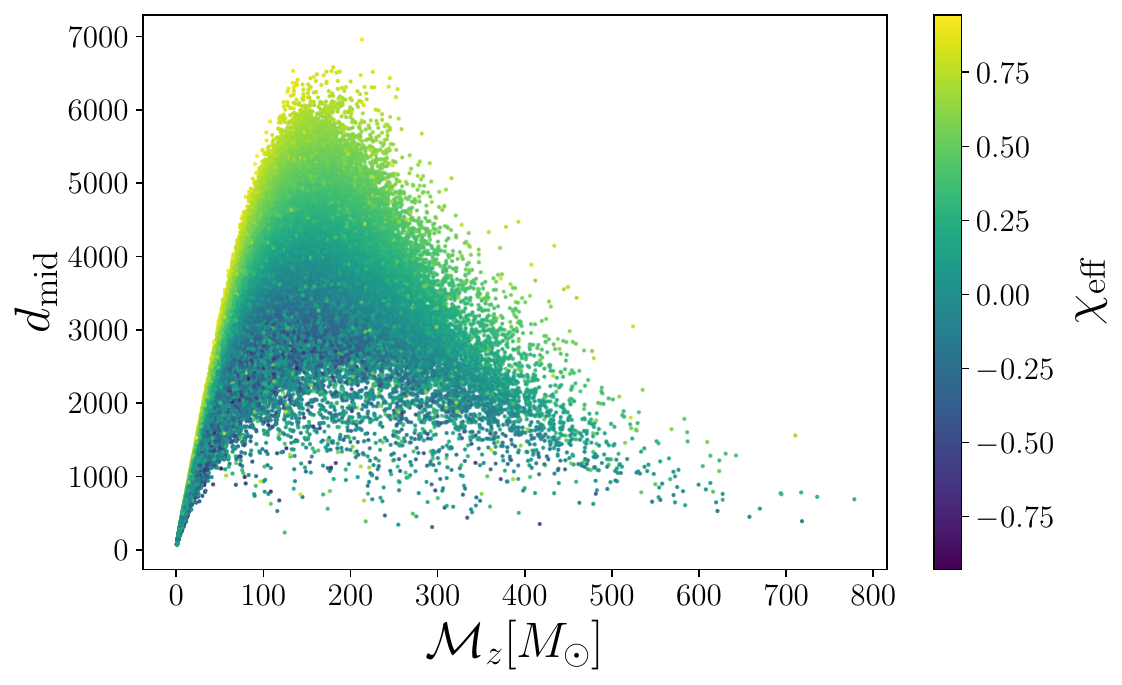}}
	\caption{Scatter plots of the selection function fitted to O4a injections with improved sensitivity, along with the sensitive distance and maximum search efficiency dependence on masses and effective spin.}
	\label{fig:o4a1_results}
\end{figure}

\begin{figure}[tbp]
	\centering
    \subfigure[$\langle VT \rangle$ obtained from equation~\eqref{eq:VT_pdet} and the $\mpdet$ model with $\chieff=0$.]{\includegraphics[width=0.53\textwidth]{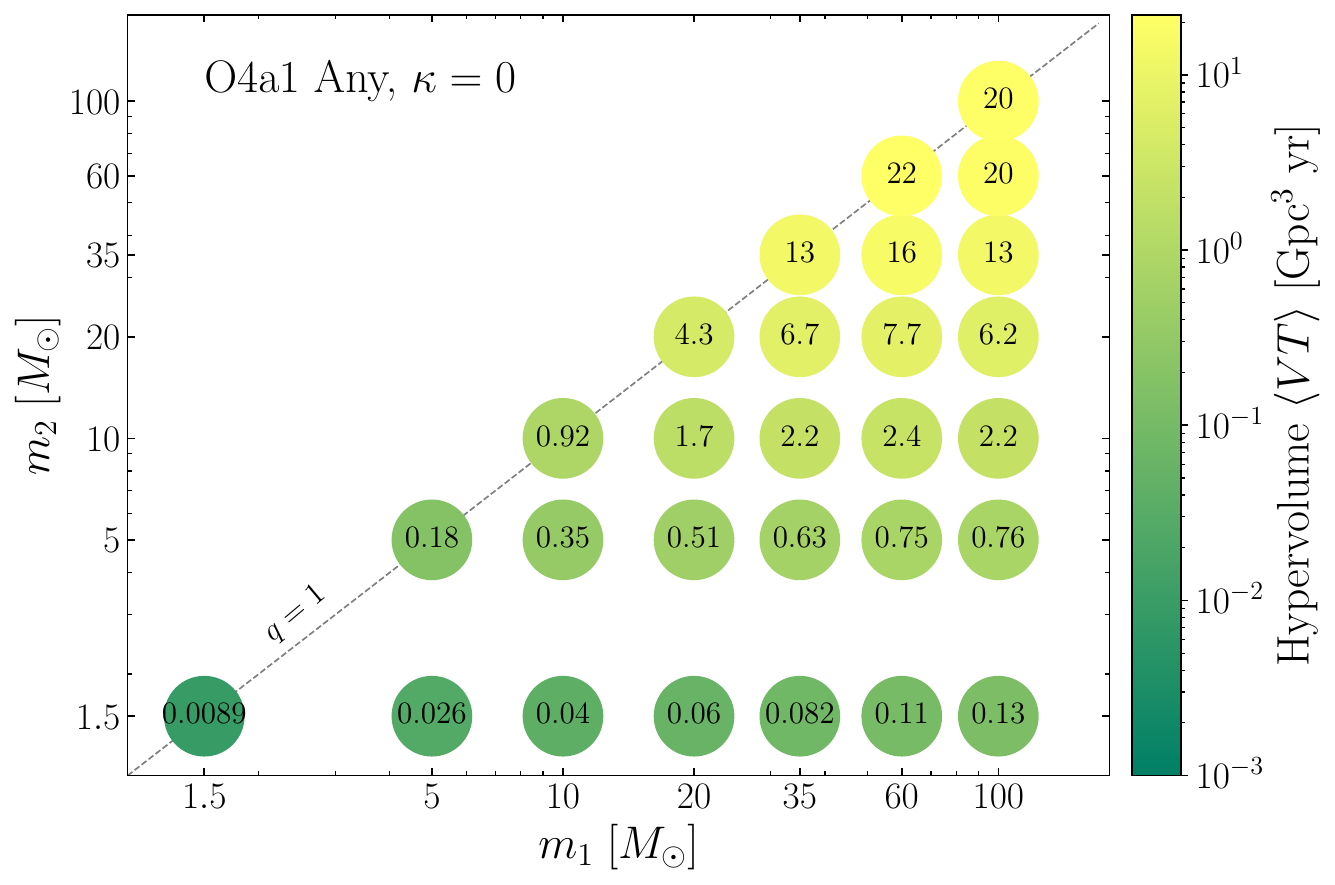}}
    \subfigure[$\langle VT \rangle$ obtained by standard injection reweighting for O4a latest rerun with improved sensitivity \citep{gwtc5}.]
    {\raisebox{0.2cm}{\includegraphics[trim=0cm 0cm 0cm 0.05cm,clip,width=0.45\textwidth]{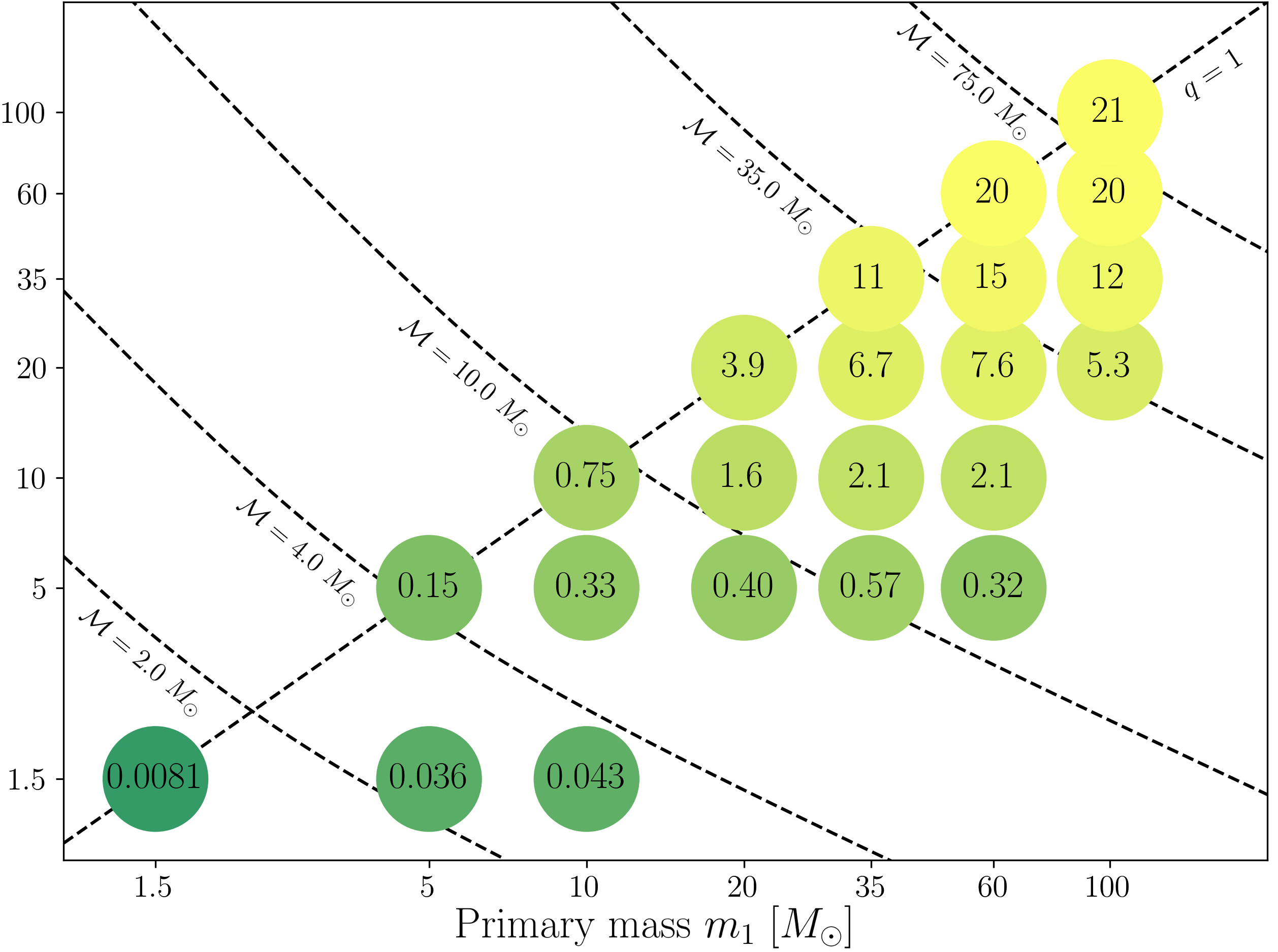}}}

	\caption{Sensitive hypervolume $\langle VT \rangle$ for O4a searches (with the latest improved sensitivity) applying a threshold of FAR $< \unit[1]{yr^{-1}}$ 
    over the component mass parameter space. Color denotes the $\langle VT \rangle$ value, on the same log scale for both plots.  Data points from (b) correspond to the central points of log-normal distributions with widths 0.1 in logarithmic source mass.}
	\label{fig:VT_o4a}
\end{figure}

Results of the selection function for the first part of the fourth observing run (O4a), fitted to sensitivity estimates for the latest improved search results released with GWTC-5, are displayed in Figure~\ref{fig:o4a1_results}. We find consistent behavior of the dependence of the sensitivity distance and maximum search efficiency throughout O4, with very similar values overall. The largest difference is the maximum of $\emax$, and thus $\mpdet$, because of the different duty cycles of the detectors between O4a and O4b. The sensitivity during O4a was slightly lower than for O4b, mainly because Virgo rejoined the detector network and hardware improvements were made to both Livingston and Hanford observatories \citep{gwtc5_introduction}. The difference in sensitivity is reflected in the sensitive hypervolume, shown in Figure~\ref{fig:VT_o4a}, compared to O4b results (Figure~\ref{fig:VT_o4b}). 

\setlength{\subfigcapmargin}{12pt}


\bibliography{o4pdet}{}
\bibliographystyle{aasjournalv7.1}



\end{document}